\RequirePackage[T1]{fontenc}
\documentclass[lettersize,journal]{IEEEtran}
\usepackage{cite}
\usepackage{booktabs}
\usepackage{amssymb}
\usepackage{tikz}
\usepackage{algorithmic}
\usepackage{graphicx}
\usepackage{stfloats}
\usepackage{textcomp}
\usepackage{xcolor}
\usepackage{comment}
\usepackage{bm}
\usepackage{enumitem}
\usepackage{makecell}
\usepackage{amsmath}
\usepackage{multirow}
\usepackage{url}
\usepackage{listings}
\usepackage{array}
\usepackage{pifont}
\usepackage{fontawesome5} %
\usepackage{colortbl}
\usepackage{threeparttable}
\usepackage[framemethod=tikz]{mdframed}
\mdfdefinestyle{customstyle}{
  linecolor=gray!100,
  linewidth=3pt,
  innerleftmargin=3pt,
  topline=false,
  rightline=false,
  bottomline=false,
  leftline=true,
  innerrightmargin=3pt,
  innertopmargin=3pt,
  innerbottommargin=3pt,
  backgroundcolor=gray!15
}
\newenvironment{custommdframed}
  {\begin{mdframed}[style=customstyle]}
  {\end{mdframed}}

\usepackage[most]{tcolorbox}

\lstdefinestyle{javastyle}{
  language=Java,
  basicstyle=\ttfamily\footnotesize,
  keywordstyle=\bfseries,
  commentstyle=\itshape\color{gray!70},
  stringstyle=\color{gray!50!black},
  showstringspaces=false,
  tabsize=2,
  columns=fullflexible,
  keepspaces=true,
  frame=single,
  framesep=3pt,
  framerule=0.4pt,
  breaklines=true
}

\newcommand{\badgeIR}[1]{\textsf{\colorbox{blue!10}{\footnotesize\textbf{IR}}}}
\newcommand{\badgeUR}[1]{\textsf{\colorbox{green!12}{\footnotesize\textbf{UR}}}}

\tcbset{
  colframe=black!10,
  colback=white,
  coltitle=black,
  fonttitle=\bfseries,
  boxrule=0.4pt,
  left=6pt,right=6pt,top=6pt,bottom=6pt,
  title style={left color=black!3,right color=black!1}
}

\AtBeginDocument{%
  }
\newtcolorbox{boxK}{
    top=2pt,
    bottom=2pt,
    left=2pt,
    right=2pt,
    boxrule = 0pt,
    toprule = 0pt, %
    colback=gray!15,   %
    colframe=white     %
}

\def\eg{\textit{e.g.,} }
\def\ie{\textit{i.e.,} }

\newcommand{\ours}[1]{\textsc{UserTrace}}

\usepackage[hidelinks]{hyperref}
\usepackage{orcidlink}
\begin{document}

\title{Analyzing and Clarifying Software Change Intentions via Project Asset Dependency Mining}

\author{Yingtao~Fang\orcidlink{0009-0000-8253-226X}, Zhi~Jin\orcidlink{0000-0003-1087-226X},~\IEEEmembership{Fellow,~IEEE,} Tiankuo~Zhao,\\
Anshun~Hu, Jia~Li, Kui~Liu, Dongming~Jin, and~Wenhao~Wang%
\thanks{Yingtao Fang, Zhi Jin, Tiankuo Zhao, Anshun Hu, Jia Li, and Wenhao Wang are with Wuhan University, Wuhan, China. E-mail: ytfang@whu.edu.cn; zhijin@whu.edu.cn; tiankuoz@whu.edu.cn; anshunhu@whu.edu.cn; jia.li@whu.edu.cn; wenhaowang@whu.edu.cn.}%
\thanks{Kui Liu is with Huawei, Shenzhen, China. E-mail: kui.liu@huawei.com.}%
\thanks{Dongming Jin is with Peking University, Beijing, China. E-mail: dmjin@stu.pku.edu.cn.}%
\thanks{Corresponding authors: Zhi Jin and Jia Li.}%
\thanks{This work has been submitted to IEEE for possible publication. Copyright may be transferred without notice, after which this version may no longer be accessible.}}

\markboth{IEEE Transactions on Software Engineering}%
{Fang \MakeLowercase{\textit{et al.}}: Analyzing and Clarifying Software Change Intentions}

\maketitle

\begin{abstract}
Software changes are often initiated by Software Change Intentions (SCIs), expressed as brief natural-language statements. Developers must clarify these intentions by consulting project documents to recover the implementation context required for code changes. This process is time-consuming and prone to misunderstanding. Large language models (LLMs), even with retrieval-augmented generation, struggle to ground SCIs in project-specific knowledge because relevant information is heterogeneous and scattered across multiple artifacts. We propose CIDER, a method for Clarifying SCIs with Domain knowledge graph-Enhanced Reasoning. CIDER first constructs a project-specific knowledge graph by semantically aligning knowledge from heterogeneous project documents and automatically generating a domain-adapted schema to guide entity and relation extraction. It then performs iterative graph-based retrieval and LLM-based clarification to transform brief SCIs into concrete implementation requirements. We evaluate CIDER on a manually annotated dataset of 267 instances from eight development projects. Compared with direct LLM-based clarification, CIDER improves correctness, completeness, and faithfulness by 110.25\%, 119.70\%, and 205.93\%, respectively. These results demonstrate the value of organizing project-specific knowledge and iteratively retrieving evidence for SCI clarification.
\end{abstract}

\section{Introduction}

\IEEEPARstart{S}{oftware} systems always need to continuously adapt to changing operating environments and requirements during the software lifecycle  \cite{10.1145/336512.336534,10.1145/2593882.2593893}. 
As a result, software changes occur frequently
\cite{dasanayake2019impact}, including adding new features, fixing bugs, and refactoring code.
Software Change Intentions (SCIs) represent these intended changes, reflect stakeholders’ intentions \cite{Nuseibeh2000RequirementsEA}, and are often conveyed to developers through brief natural-language statements \cite{lucassen2016improving,zanjani2014impact}. 
SCIs indicate that certain updates are needed for the software, without specifying how to make the changes \cite{knauss2015patterns,coughlan2003communication}. 
Properly updating software requires accurately understanding these software change intents. But the SCIs are usually expressed too briefly. When developers receive an SCI, they need to consult the experts with project development experience or refer to relevant project documents, such as requirements specifications, design documents, and interface descriptions, in order to determine what needs to be changed and how the changes should be made.
Accurately clarifying SCIs has become key to successful software changes.

Existing research on intention clarification has mainly focused on the user side, usually clarifying user needs through iterative interviews \cite{10.1007/s00766-022-00383-7,debnath2021ideas,jin2026reqelicitgym} or user feedback analysis \cite{pagano2013feedback,guzman2014features}. 
This line of work falls within the scope of user requirements elicitation, with the aim of understanding user intents as comprehensively and accurately as possible before development begins. 
On the contrary, clarifying SCIs is from the developer's perspective, and its core goal is to help developers understand how SCIs will be implemented in the current project.
Specifically, SCI clarification basically involves adding the knowledge related to the SCI based on the project background and the current project documents. The goal is to concretize change intentions from the perspective of how the change will be implemented in the project.
By extracting and supplementing the design and implementation-related details from project documents, the SCIs are transformed into clarified implementation requirements that can serve as implementation guidelines.

At present, SCI clarification is mostly done manually. 
Developers often spend substantial effort searching through numerous project documents for relevant information, and even then, there's no guarantee that what they find will be relevant or useful. 
As a result, SCI clarification has become a bottleneck for timely software updates. 
Recent advances in LLMs have led to their increasing adoption in software engineering \cite{hou2024large,chen2021evaluating,jimenez2023swe,hossain2024deep,yang2024evaluation}, making it promising to use them to help developers identify and synthesize project knowledge. 
However, LLMs are constrained by fixed parametric knowledge and limited context windows, making it difficult to understand project-specific terminology and process large-scale project documentation. 
RAG \cite{lewis2020retrieval} mitigates this limitation by incorporating external knowledge into model reasoning. 
Nevertheless, conventional vector-based RAG methods \cite{izacard2022few,karpukhin2020dense,izacard2021leveraging} mainly retrieve isolated semantically similar evidence and struggle with cases requiring connections across multiple documents. 
Graph-based RAG methods \cite{edge2024local,gutierrez2025memory,guo2024lightrag} provide an alternative by organizing project knowledge as entities and relations, thereby enabling cross-document association and multi-hop reasoning. 
However, they still face two key challenges in practical applications. 
(1) \textbf{Knowledge Modeling Challenge}. Project assets are domain-specific and heterogeneous. Domain specificity makes it difficult for general-purpose LLMs to understand domain-specific terminology and knowledge, which hinders accurate entity and relation extraction. In addition, project documents contain knowledge in heterogeneous forms, spanning text, tables, and images, which poses challenges for modeling this knowledge in a unified knowledge graph.
(2) \textbf{Knowledge Retrieval Challenge}. SCI-related knowledge often spans heterogeneous documents from different development stages, making accurate and comprehensive retrieval challenging.

To address these challenges, we propose CIDER, a method for clarifying SCIs enhanced by a domain knowledge graph, which includes two steps: knowledge graph construction and iterative intent clarification.
First, to address the knowledge modeling challenge, CIDER transforms heterogeneous project documents into a unified Markdown-based textual representation, providing a basis for jointly modeling heterogeneous knowledge in a graph.
In addition, to address the domain specificity of project assets, CIDER introduces an automatic schema generation mechanism, which can dynamically build domain-adapted schemas for the current project and use them to guide the extraction of entity and relationship instances.
This way of explicitly abstracting domain concepts and relationships provides a guide for LLMs to better understand project-specific terminology and structures.
This stage ultimately integrates knowledge from heterogeneous project documents into a unified structured graph.
Second, to address the knowledge retrieval challenge, CIDER designs an iterative retrieval-and-clarification mechanism, which performs multi-round graph-based retrieval to progressively identify missing evidence, narrow the retrieval space, and focus on evidence relevant to the SCIs to be clarified.
CIDER then generates the clarification results based on the accumulated relevant evidence.

To evaluate CIDER, we collected documents from seven GitHub projects released after 2025 and a real project from an IT company, covering domains such as blockchain, cloud computing, finance, AI, and chip design. Based on the project documents, we manually constructed a dataset of 267 SCI instances, each containing an initial SCI, verified implementation requirements, and the original evidence snippets used for clarification. We evaluated the quality of the clarified results generated by CIDER and the baselines. Compared with direct LLM-based clarification, CIDER achieves relative improvements of 110.25\%, 119.70\%, and 205.93\% in correctness, completeness, and evidence faithfulness, respectively. Compared with HippoRAG2 \cite{gutierrez2025memory}, a graph-based RAG baseline, CIDER improves the three metrics by 9.06\%, 35.97\%, and 15.14\%, respectively. In addition, CIDER can build reliable knowledge graphs and retrieve more relevant evidence. Ablation studies also confirmed the effectiveness of automatic schema generation and iterative SCI clarification. Human evaluation further shows that model-based evaluation is broadly consistent with human judgment, while a technical expert from the company that provided the internal project data considers the generated clarifications generally useful for supporting project-specific implementation analysis. CIDER achieves higher clarification correctness than the evaluated coding agents, and supplying its clarifications improves code generation over the agents' own clarification before coding in both tested agent configurations.

The main contributions of this work are as follows:
\begin{itemize}
    \item \textbf{Project knowledge-grounded SCI clarification.} We investigate SCI clarification from the developer's perspective, using project-specific knowledge to translate initial change intentions into evidence-supported implementation requirements.
    \item \textbf{A domain knowledge graph-enhanced method.} We propose CIDER, which combines automatic domain-adapted schema generation for unified modeling of heterogeneous project knowledge with iterative retrieval and clarification to identify and accumulate relevant evidence.
    \item \textbf{A dataset and evaluation resources.} We construct 267 SCI instances from seven public projects and one industrial project, each with a verified clarification and supporting evidence. We release the public-project data, source code, and evaluation scripts.
    \item \textbf{Evidence of effectiveness and practical usefulness.} Comparative and ablation studies demonstrate CIDER's benefits for clarification quality, retrieval relevance, and graph reliability. Human and expert evaluations support assessment consistency and practical usefulness. Independent comparisons show higher clarification correctness for CIDER than for the evaluated coding agents, while supplying CIDER clarifications improves code generation over the agents' own clarification before coding in both tested agent configurations.
\end{itemize}

\section{Motivation Example}

\begin{figure*}[!t]
    \centering
    \includegraphics[width=0.86\linewidth]{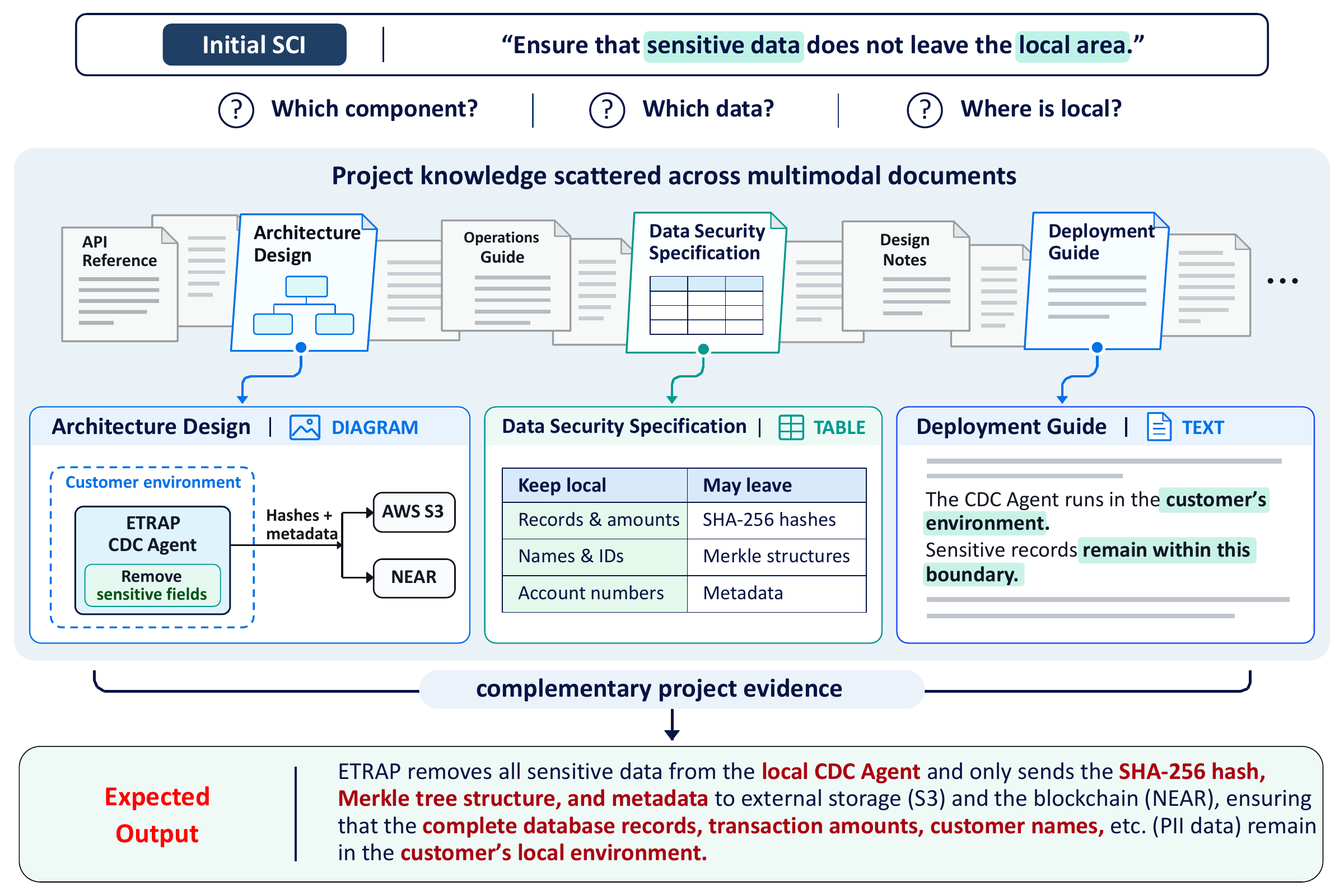}
    \caption{Motivating example of SCI clarification in ETRAP. The initial request to keep sensitive data local leaves the responsible component, sensitive data, and local boundary unspecified. Complementary evidence scattered across an architecture diagram, a data security table, and deployment text identifies the CDC Agent, distinguishes data that must remain local from data that may leave, and defines the customer's environment as the local boundary. The expected output integrates this evidence into concrete implementation requirements. Red text highlights the project-specific details made explicit through clarification.}
    \label{fig:moti}
\end{figure*}

We present an example of clarifying SCIs as shown in Figure \ref{fig:moti}. ``Ensure that sensitive data does not leave the local area'' is a request to prevent sensitive data from leaving the local environment, without specifying how this constraint should be enforced.
When receiving the SCI, developers may need first to determine which data should be treated as sensitive data, what is the boundary of the ``local area'', and which system component is responsible for enforcing this constraint before they proceed to coding. 
In other words, they need to integrate knowledge of specific projects by consulting project documents and consolidating scattered but complementary background evidence, thereby transforming SCI into concrete change implementation requirements that explicitly specify all constraints, objects, and scope.

As illustrated in Figure~\ref{fig:moti}, developers determine from the component diagram in the architecture design document that the `ETRAP CDC Agent' is responsible for removing sensitive data. They further identify from the table in the data security specification which data are considered sensitive and must remain local, and which data may be transmitted to external storage. By referring to the deployment guide, they confirm that the ``local area'' specifically refers to the client-side local runtime environment.

As shown in this example, clarifying SCIs is essentially the process of locating, connecting, and integrating dispersed project knowledge. Currently, it largely relies on manual effort and human-to-human communication, which is tedious, time-consuming, and prone to errors due to missing evidence or misunderstandings. 
This motivates us to propose a method to automatically extract relevant information from various project documents with the proposed SCI, and to form the change implementation requirements with clear change constraints, objects, and scope.

\section{Approach}

\begin{figure*}[!t]
    \centering
    \includegraphics[width=0.99\linewidth]{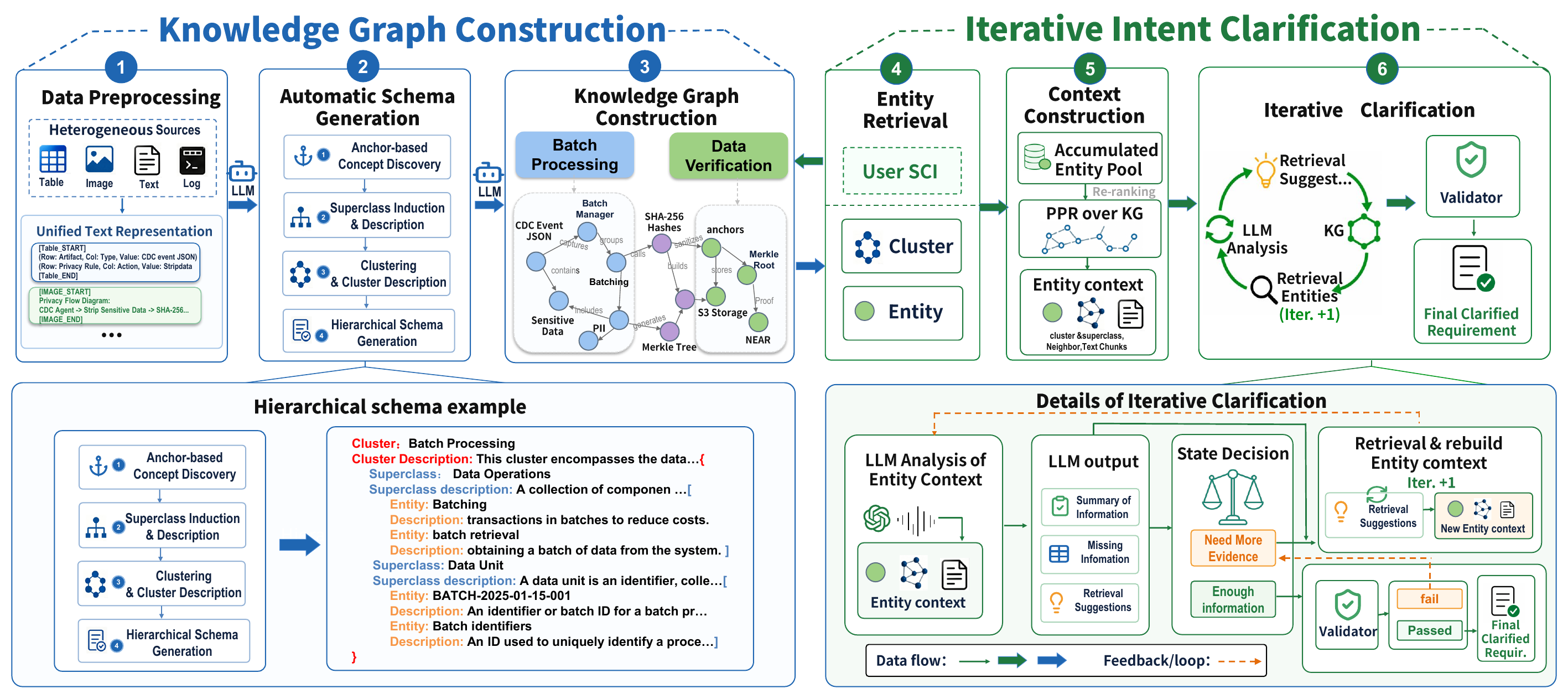}
    \caption{Overview of CIDER. Knowledge graph construction (steps 1--3) converts heterogeneous project artifacts into unified text, automatically induces a project-specific hierarchical schema, and uses the schema to guide entity and relation extraction. Iterative intent clarification (steps 4--6) retrieves relevant entities and document evidence for the input SCI, accumulates evidence across iterations, and uses information gaps to guide further retrieval. A validator checks candidate clarifications for evidence support and hallucinated content. The lower panels illustrate the schema hierarchy and the iterative clarification process.}
    \label{fig:overview}
\end{figure*}

In this section, we present CIDER, an iterative intent clarification approach based on knowledge graph enhanced RAG.

\subsection{Overview}

The overall framework of CIDER is shown in Figure \ref{fig:overview}. It consists of two stages: knowledge graph construction, and iterative intention clarification.

\textbullet \hspace{0.25cm} \textbf{Knowledge Graph Construction:}
CIDER converts various project artifacts, which may contain heterogeneous representations like text, images, tables and logs into unified text representation. Then it uses LLMs to extract entities and relations and organizes them into a structured knowledge graph.

\textbullet \hspace{0.25cm} \textbf{Iterative Intention Clarification:}
Given an SCI, CIDER iteratively retrieves and summarizes graph-grounded evidence, progressively identifies the missing context related to the SCI, and generates clarified implementation requirements.

\subsection{Knowledge Graph Construction}

In this stage, CIDER models software project documents as a structured knowledge graph to capture cross-document relationships that support SCI clarification. The knowledge modeling challenge arises from both the heterogeneity of these documents and the project-specific knowledge they contain. Relevant information may appear in screenshots and tables as well as text, and interpreting it often requires understanding domain terminology, proprietary component names, and implicit relationships among parts of the system. Without guidance on which concepts and relationships matter in the project, a general-purpose LLM may miss or misinterpret them during open-ended extraction. The resulting errors can reduce the reliability of the graph and the evidence it provides for SCI clarification.

To address this challenge, CIDER first converts heterogeneous content into a common textual representation so that information from different sources can be modeled jointly. A schema defined by domain experts can guide extraction by specifying the entity and relation types relevant to the project~\cite{sainz2024gollie}. However, constructing such a schema requires expert time and effort, and a schema designed for one project may need to be adapted before it can be used in another. CIDER therefore automatically induces a schema from the project documents. The resulting schema helps the LLM interpret project-specific concepts and constrains the types of entities and relations it extracts.

\subsubsection{Data Preprocessing}
The goal of preprocessing is to convert heterogeneous artifacts into a unified textual representation. For common non-textual and structured content embedded in project documents, CIDER adopts the following processing strategies.
$(1)\ Image\ processing:$ We use the multimodal LLM, Doubao-Seed-1.6-Vision \cite{bytedance2025seed16}, to generate structured textual descriptions that preserve semantic information from both textual and visual elements. Traditional optical character recognition (OCR) methods, such as Tesseract \cite{smith2007tesseract}, focus on recognizing text in images. In contrast, we use the multimodal LLM to also express visual relationships in text, such as the sequence of steps indicated by arrows in a flowchart.
$(2)\ Table\ processing:$ Tables organize information along two dimensions. Although Markdown can retain a tabular layout, the correspondence between cell values and their row and column attributes may be difficult to recover during subsequent text-based extraction. CIDER therefore unfolds each table cell along both dimensions into a structured (row attribute, column attribute, cell value) record, making these associations explicit in the textual representation.
$(3)\ Log\ processing:$ For logs, we use Drain3, an online log template miner based on the Drain algorithm \cite{he2017drain}. Drain3 incrementally clusters raw logs into event templates, providing a denoised and abstracted representation for subsequent extraction.
After preprocessing, we replace each processed block with its textualized counterpart at the same document position and mark its boundaries, \eg, with $[IMAGE\_START]$ and $[IMAGE\_END]$. Finally, this preprocessing step converts the original heterogeneous artifacts into Markdown-formatted documents containing only textual content.

\subsubsection{Automatic Schema Generation}
To adapt to different projects, CIDER automatically generates a project-specific hierarchical schema. This schema organizes the core concepts in project documents into a structured form, helping the model better capture the overall project context and providing explicit semantic priors for subsequent knowledge extraction.

Specifically, we first use concepts appearing in images and tables as semantic anchors, and perform initial concept discovery in the documents based on these anchors. The intuition is that terms in images and tables are often explicitly organized by developers, and are therefore relatively reliable, stable, and semantically dense. As a result, they provide high-quality cues for guiding the model to understand domain documents. Notably, this step does not aim to directly produce the final graph entities, but to obtain candidate concepts that reflect the project structure and support later schema induction. Based on these anchor-guided candidates, the LLM further generates corresponding superclasses, \ie, higher-level abstract concepts that subsume semantically similar entities (for example, the superclass of ``Washington'' can be ``Location''), and their descriptions.  We then embed the superclass representations, cluster them, and generate one description for each cluster. During clustering, we use the silhouette coefficient to determine the number of clusters and obtain a more stable structural partition.

The final schema has three levels: clusters, superclasses, and entities. This hierarchical abstraction enables the model to understand the project structure at multiple granularities. Specifically, clusters capture the major modules of the project; superclasses characterize the categories of components or concepts within each module; and entities correspond to finer-grained functional units or concrete concepts. For example, in the hierarchical schema example shown in the lower-left part of Figure~\ref{fig:overview}, a cluster may describe \textit{Batch Processing}; within this cluster, a superclass may describe \textit{Data Operations}; and its entities may include \textit{Batching} and \textit{batch retrieval}. 
In this way, the schema provides both global structural information about the project, such as its functional modules, and local semantic details, such as example terms and concepts under each module or component, thereby guiding subsequent knowledge extraction.

\subsubsection{Knowledge Graph Modeling}
After generating the project-specific schema, we use it to guide LLM-based knowledge extraction. Unlike open-ended extraction, schema-guided extraction provides an explicit conceptual framework, turning unconstrained entity recognition into a structure-constrained process of categorization and identification. This helps reduce ambiguity in domain terminology and improve extraction consistency. Specifically, the schema is included in the prompt to guide the LLM in extracting an entity set $E$ and a relation set $R$ from domain documents. We then deduplicate entities using exact string matching and construct a knowledge graph, where entities are nodes and relations are edges.  For each node, we retain the entity name, its associated superclass and cluster, their corresponding descriptions, and the index of the supporting source chunk. For each edge, we record the head entity, tail entity, relation label, and supporting source chunk. The resulting graph preserves both the structured semantics of domain knowledge and traceable links to original evidence, thereby supporting subsequent graph-based retrieval and iterative intent clarification.

\subsection{Iterative Intent Clarification}
To address the challenge that relevant evidence is often scattered across multiple documents and cannot be accurately or sufficiently retrieved in a single round, we design an iterative intent clarification strategy. Through multi-round retrieval, evidence accumulation, and feedback-driven clarification, this strategy progressively expands and refines the evidence relevant to the SCI, and ultimately clarifies the SCI based on the accumulated high-quality evidence.

\subsubsection{Entity Retrieval}

CIDER first encodes the input SCI as a semantic embedding and uses it to retrieve relevant entities from the knowledge graph. To improve efficiency and reduce interference from irrelevant entities, we adopt a two-level hierarchical retrieval strategy. Specifically, CIDER first computes the similarity between the SCI and the semantic clusters in the graph to identify the most relevant clusters, and then performs fine-grained retrieval only within these candidate clusters. This process resembles how developers locate functionality in practice: they typically first identify potentially relevant modules and then search within them for specific functions, components, or functional units. Compared with globally traversing all entities in the graph, this strategy reduces the search space by exploiting cluster-level semantic structure, thereby improving retrieval efficiency.

\subsubsection{Context Construction}

The retrieved entities are incorporated into a global accumulated entity pool for unified management. In each iteration, newly discovered entities are added after deduplication together with their metadata, including the iteration in which they are first discovered and their source type, such as initial retrieval, model-generated prompts, or user-provided feedback. This pool supports cross-iteration evidence accumulation, avoids fragmentation across retrieval rounds, and provides a unified basis for subsequent evidence expansion.

CIDER then dynamically re-ranks all entities in the pool, prioritizing those with higher semantic relevance, those introduced through user supplementation, and those added more recently. After ranking, the top-k entities are selected as seeds for the Personalized PageRank (PPR) algorithm \cite{haveliwala2002topic}, which performs random walks over the knowledge graph to retrieve original text chunks closely associated with them. Finally, CIDER integrates three types of information to construct the entity context for the current iteration: (1) the semantic cluster and superclass information of each entity; (2) its directly connected neighboring relations in the graph; and (3) the relevant textual content retrieved by PPR. The resulting entity context preserves both the semantic organization of the graph and the supporting evidence from the original documents, thereby providing the basis for SCI clarification in the current iteration.

\subsubsection{Iterative Clarification}
After obtaining the entity context for the current iteration, CIDER enters a state-driven interactive clarification stage, in which the LLM determines whether the current evidence is sufficient for SCI clarification and decides the next action accordingly.

Specifically, the model first analyzes the evidence in the current context and outputs a state label, either $enough$ or $need\_more$. Here, $enough$ indicates that the current evidence is sufficient for clarification, whereas $need\_more$ indicates that additional evidence is still required. At the same time, the model also produces a summary of the information already obtained, an analysis of the missing information, and retrieval suggestions for the next round.

When the state is $need\_more$, CIDER uses the information-gap description and retrieval suggestions generated by the model to trigger a new round of entity retrieval and context construction, thereby continuing the iterative clarification process. If iterative clarification still fails to clarify the SCI after the maximum number of rounds, \ie, the state remains $need\_more$, CIDER can return a response based on the evidence accumulated so far.

When the state is $enough$, the model generates a preliminary clarified result based on the accumulated evidence. To improve output reliability, we further introduce a post-verification mechanism to check whether the clarification is supported by the retrieved evidence and contains no fabricated or hallucinated content. Only outputs that pass verification are returned as final results. Outputs that fail verification are rejected, and CIDER re-enters the $need\_more$ state for further iteration.

Through this closed-loop process of retrieval, accumulation, assessment, and re-retrieval, CIDER progressively expands and refines the evidence relevant to the SCI while continuously deepening its understanding of SCI semantics, thereby supporting the generation of more reliable clarification results. 

Additionally, in practical use, CIDER can be switched to a human-in-the-loop mode. When the maximum preset number of iterations is reached and the SCI still cannot be clarified, CIDER generates suggestions to guide the user in providing more detailed SCI information, and then continues the iterative clarification process based on the supplemented input.

\section{Study Design}

\subsection{Dataset}\label{subsec:dataset}
To evaluate the SCI clarification capability of CIDER, we construct a dataset specifically for intent clarification. Since CIDER targets SCIs arising in complex, domain-specific development environments, the selected projects should contain rich domain knowledge while minimizing potential overlap with LLM training data to reduce the risk of data leakage.

Based on these considerations, we selected projects using four criteria: 1) public projects had to be released after 2025 to reduce data leakage risk; 2) they had to contain sufficient project-level documentation, such as design documents, interface specifications, and usage instructions; 3) the documents had to provide implementation-relevant information, including functional modules, domain concepts, system constraints, interfaces, data objects, and usage scenarios; and 4) to reduce dependence on a single domain-specific organization of knowledge, the projects were selected to cover different domains, with differences in domain terminology, system structure, data organization, and usage workflows. We also considered variation in document count, text volume, documentation hierarchy, and the complexity of cross-document relationships. Following these criteria, we collected seven GitHub projects and one internal project from an IT company.

We recruited three Ph.D. students, each with three years of software development experience, to construct and review the dataset. Two students served as annotators, neither of whom had participated in the design of CIDER, to reduce potential bias in dataset construction. The annotators inspected the project documents to identify functional features and implementation details. Based on possible development change scenarios, such as adding new features, modifying existing behaviors, or clarifying business logic, they wrote concise initial SCIs. For each SCI, the corresponding annotator located supporting evidence snippets in the original project documents and used them to formulate concrete change implementation requirements as the gold clarification result. The evidence snippets were retained for validation and evaluation. Each instance thus consists of an initial SCI, a gold clarification result, and corresponding supporting evidence snippets.

\begin{table*}[!t]
\centering
\begin{threeparttable}
\caption{Statistics of the SCI clarification dataset.}
\label{tab:evalsys}
\begin{tabular*}{\linewidth}{@{\extracolsep{\fill}}l l r r r@{}}
\toprule
\textbf{Project Name} & \textbf{Domain} & \textbf{\#Docs} & \textbf{\#Chars} & \textbf{\#Instances} \\
\midrule
Etrap-main & Blockchain & 6 & 112,094 & 27 \\
FinSight-main & Finance & 2 & 65,176 & 19 \\
GigStream-main & Finance & 24 & 436,860 & 32 \\
Kraan-master & Cloud Computing & 4 & 42,434 & 30 \\
Notes-mcp-main & AI & 5 & 47,145 & 33 \\
Stock-agent-ops & Finance & 9 & 80,152 & 21 \\
PocketFlow-Tutorial-Codebase & AI & 187 & 2,669,986 & 24 \\
Complex multi-hop\tnote{a} & AI & 187 & 2,669,986 & 31 \\
Internal dataset & Chip Design & 13 & -- & 50 \\
\bottomrule
\end{tabular*}
\begin{tablenotes}[flushleft]
\footnotesize
\item[a] The multi-hop subset shares the PocketFlow document corpus; its documents and characters are not additional data.
\end{tablenotes}
\end{threeparttable}
\end{table*}

The third student reviewed the constructed instances against five criteria: (1) whether the SCI specified a clear and reasonable development task; (2) whether the initial SCI, gold clarification, and selected evidence referred to the same task scenario; (3) whether the evidence snippets could be traced to content in actual project documents; (4) whether factual statements in the gold clarification were supported directly or jointly by the evidence snippets; and (5) whether the initial SCI required clarification without being so broad that relevant project evidence could not be reliably identified. Instances that satisfied all criteria were included in the dataset. For instances that initially failed the review, the corresponding annotator and the reviewer discussed the issues and revised the annotations. Revised instances were included only when both agreed that all criteria were satisfied; instances for which agreement could not be reached were discarded.

Finally, we obtained 267 SCI instances. The dataset statistics are shown in Table~\ref{tab:evalsys}. The multi-hop subset was constructed from the relatively large PocketFlow-Tutorial-Codebase project and contains SCI instances whose clarification requires complex multi-hop reasoning.

\subsection{Research Questions}

\noindent\textbullet \hspace{0.25cm} \textbf{RQ1: How does CIDER perform on SCI clarification compared with LLMs and existing RAG methods?} RQ1 evaluates whether CIDER can achieve better clarification performance than direct LLM-based methods and representative RAG methods by incorporating project-specific engineering knowledge.

\noindent\textbullet \hspace{0.25cm} \textbf{RQ2: Can CIDER retrieve more complete and relevant evidence?} Since SCI clarification depends on key intent-related evidence, RQ2 examines whether CIDER retrieves supporting evidence more comprehensively and accurately than existing graph RAG methods.

\noindent\textbullet \hspace{0.25cm} \textbf{RQ3: Can CIDER construct a more reliable knowledge graph?} As the knowledge graph is a key intermediate artifact for retrieval and clarification, RQ3 evaluates whether CIDER constructs higher-quality knowledge graphs than advanced graph RAG methods.

\noindent\textbullet \hspace{0.25cm} \textbf{RQ4: What are the contributions of the key components in CIDER?} RQ4 investigates the effectiveness of the automatic schema construction module and the iterative intent clarification mechanism through ablation studies.

\noindent\textbullet \hspace{0.25cm} \textbf{RQ5: How do human evaluators assess the clarification results of CIDER?} RQ5 uses human judgment to examine the quality of CIDER's clarification results and further incorporates expert assessment to evaluate their practical usability in project-specific development contexts.

\noindent\textbullet \hspace{0.25cm} \textbf{RQ6: Do CIDER clarifications improve downstream code generation?} RQ6 examines whether supplying CIDER clarifications improves code generation by LLMs and coding agents, and compares CIDER with agents that independently clarify SCIs using project materials.

\subsection{Evaluation Metrics}

\subsubsection{Metrics for Clarification Quality (RQ1, RQ4, RQ6).}\label{subsec:clarification-metrics} Because model-generated clarified contents may be semantically consistent with the manually annotated ground truth while differing in wording, traditional lexical matching or alignment-based metrics are not suitable for evaluation \cite{sai2022survey,mastropaolo2024evaluating}. Following recent work on LLM-as-a-judge \cite{liu2023g} and evaluation practices in graph-based RAG systems \cite{xiang2025use}, we assess the quality of clarification results from three complementary dimensions: \textit{Correctness}, \textit{Completeness}, and \textit{Faithfulness}. These metrics are designed to capture factual consistency, information coverage, and evidence grounding, respectively.

\textit{Correctness} measures whether the generated clarification is factually consistent with the ground truth. We employ an LLM-based judge with a structured rubric to assign an integer score from 1 to 5. The rubric explicitly constrains the scoring process by requiring the judge to check for factual consistency, absence of contradictions, and avoidance of unsupported claims. Notably, we enforce a hard constraint that if the generated clarification contains critical hallucinations or contradictions with the ground truth, the correctness score is capped at 2, ensuring that severe factual errors are penalized. Detailed scoring standards and integer definitions for all metrics are available in the provided replication package.

\textit{Completeness} evaluates whether the generated clarification covers all key information contained in the ground truth. We formulate it as a fact-level coverage metric. Specifically, we first decompose the gold clarification result into a set of atomic facts $F$. We then use an LLM-based matcher to determine whether each fact $f \in F$ is semantically covered by the generated clarification $G$. Let $M(f,G)$ denote a boolean function indicating whether fact $f$ is covered by $G$. The completeness score is defined as:
\[
Completeness = 5 \times \frac{|\{f \in F \mid M(f,G)\}|}{|F|}.
\]

\textit{Faithfulness} measures whether the generated clarification is supported by the human-annotated gold evidence for the corresponding SCI. We formulate it as a claim-to-evidence alignment metric. Specifically, we first decompose the generated clarification into a set of atomic statements $A$. Each statement $a \in A$ is then verified against the gold evidence snippets $E^*$ using an LLM-based verifier. The same gold evidence is used to evaluate all methods for a given SCI. Let $S(a,E^*)$ denote a boolean function indicating whether statement $a$ is supported by $E^*$. The faithfulness score is defined as:
\[
Faithfulness = 5 \times \frac{|\{a \in A \mid S(a,E^*)\}|}{|A|}.
\]

\subsubsection{Metrics for Retrieval Capability (RQ2).}
To evaluate the model's ability to retrieve evidence relevant for SCI clarification, we adopt two complementary metrics inspired by GraphRAGBench\cite{xiang2025use}: \textit{Context Relevance} and \textit{Evidence Recall}. Let $x$ denote the input SCI, $C$ the set of retrieved contexts, and $E^*$ the gold evidence snippets required to clarify $x$.

\noindent\begin{minipage}{\linewidth}
\textit{Context Relevance} measures how well each retrieved context aligns with the intent of the SCI.

\[
Context\ Relevance = \frac{1}{|C|}\sum_{c \in C} r(c, x, E^*),
\]
\end{minipage}

$C$ represents the set of retrieved contexts, $x$ represents the SCI, $E^*$ represents the evidence set, and the operator $r(\cdot)$ is used to determine whether the context $c$ is related to the SCI $x$ and the evidence $E^*$.

\textit{Evidence Recall} measures retrieval completeness by checking whether all gold evidence snippets are captured in the retrieved set:
\[
Evidence\ Recall = \frac{1}{|E^*|} \sum_{e \in E^*} \mathbf{1}(s(e, C)),
\]
where $\mathbf{1}(s(e, C)) = 1$ if gold snippet $e$ is covered by $C$, and 0 otherwise. Both metrics range from 0 to 1, with higher values indicating more relevant and complete evidence retrieval.

\subsubsection{Metrics for Knowledge Graph Reliability (RQ3).}
Evaluating the quality of automatically constructed knowledge graphs at scale through manual inspection is infeasible due to the large number of entities and relations. To provide a quantitative and reproducible assessment, we employed a set of indirect but principled indicators to evaluate the faithfulness and scale of the graph.

\textit{Entity and Relation Hallucination Rates} quantify the faithfulness of graph nodes and edges with respect to the source documents. We adopt an automated string-based check as a proxy. For entities, each node name is compared (case-insensitive substring match) against the concatenated project documents. Nodes not appearing in the source text are counted as hallucinations. For relations, a relation is deemed faithful only if both its head and tail entities appear in the source documents. Relations failing this criterion are counted as hallucinations. Finally, we compute the proportion of hallucinated entities/relations among all entities/relations.

Entity and relation numbers quantify the scale of the graph. Faithfulness is the primary metric for evaluating graph reliability, while scale serves only as an auxiliary measure to indirectly assess whether the graph comprehensively represents the knowledge in project documents. Together, they evaluate whether the constructed graph can cover the documents broadly while ensuring reliability and avoiding hallucinations.

\subsubsection{Metrics for Human Evaluation Consistency (RQ5).}

To examine whether model-based evaluation is consistent with human judgment, we follow prior work and adopt mean absolute error (MAE) and concordance correlation coefficient (CCC). MAE~\cite{willmott2005advantages} measures the average numerical gap between model-based and human scores, with a smaller value indicating a smaller discrepancy. CCC~\cite{lin1989concordance} further assesses the agreement between the two sets of scores by jointly considering correlation and numerical concordance, with a larger value indicating stronger consistency.

\subsection{Baselines}~\label{subsec:baselines}

\noindent\textbullet \hspace{0.25cm} \textbf{Base LLM} receives the initial SCI and generates a clarification using its pretrained knowledge. This baseline measures how much implementation detail the model can infer from the change request alone.\\
\textbullet \hspace{0.25cm} \textbf{ALL Context} supplies the initial SCI and the full set of project documents in a single prompt. The LLM must identify which details support the requested change within the supplied documents. This baseline applies when the documents fit within the model's context window.\\
\textbullet \hspace{0.25cm} \textbf{Vanilla RAG} splits the project documents into text chunks and ranks them by their similarity to the initial SCI. The LLM receives the top-$k$ chunks as context for generating the clarified implementation requirement.\\
\textbullet \hspace{0.25cm} \textbf{GraphRAG}~\cite{edge2024local} constructs a graph of entities and relationships from the project documents. We evaluate two retrieval modes. Global search draws on summaries of graph communities, whereas local search combines information about entities relevant to the SCI with related text passages.\\
\textbullet \hspace{0.25cm} \textbf{HippoRAG2}~\cite{gutierrez2025memory} integrates passages into its knowledge graph and uses an LLM during retrieval to identify relevant facts. Given an SCI, it uses Personalized PageRank to rank passages connected to those facts. The LLM uses the retrieved passages as evidence when generating the clarification.

\subsection{Experiment Settings}
To ensure fair comparison in RQ1--RQ5, CIDER and all baselines use DeepSeek-V3~\cite{liu2024deepseek} as the text model for knowledge extraction and SCI clarification, with Qwen text-embedding-v1~\cite{alibaba2026embedding} used wherever semantic embeddings are required. We use GPT-5.1~\cite{openai2026gpt51} as the evaluator for automatic assessment of clarification quality. In RQ2, we evaluate the first 2,048 retrieved tokens for every method.

For downstream code generation in RQ6, we use GPT-5.6 Sol and DeepSeek-V4 Flash for direct code generation, and evaluate two coding agents, Codex and OpenCode, both configured with GPT-5.6 Sol. We compare nine input conditions: SCI, SCI with human reference clarification, and SCI with clarification generated by CIDER or one of the six baselines. Direct LLMs receive the code context with the target implementation hidden. Coding agents additionally access project documentation, and their SCI baseline includes self-clarification before code generation. Within each configuration, we use the same invocation interface, prompt template, and generation parameters. One candidate implementation is generated for each evaluated task and input condition. Evaluation tests are withheld during generation, and iterative code repair based on test feedback is not permitted.

\section{Experimental Results and Analysis}

\subsection{RQ1: How does CIDER perform on SCI clarification compared with LLMs and existing RAG methods?}
To answer RQ1, we compare CIDER with direct LLM-based clarification (Base LLM), full-context prompting (ALL Context), and retrieval-augmented methods. All methods use the same base language model. Base LLM receives only the initial SCI, while methods that use project knowledge draw on the same preprocessed documents for each project. This setup allows us to examine how different ways of organizing and using project knowledge affect clarification quality. Table~\ref{tab:RQ1} reports correctness, completeness, and evidence faithfulness scores and supports the following four findings.

\begin{table*}[!t]
\centering
\begin{threeparttable}
\caption{Performance of CIDER and Baseline Methods on the SCI Clarification Task}
\label{tab:RQ1}
\small
\definecolor{scoreblue}{RGB}{123,197,216}
\setlength{\tabcolsep}{2pt}
\begin{tabular}{>{\raggedright\arraybackslash}m{0.17\linewidth}|*{7}{>{\centering\arraybackslash}m{\dimexpr(\linewidth-0.17\linewidth-16\tabcolsep-\arrayrulewidth)/7\relax}}}
\toprule
Project & \makecell{Base\\LLM} & \makecell{ALL\\Context} & \makecell{Vanilla\\RAG} & \makecell{GraphRAG\\Global} & \makecell{GraphRAG\\Local} & HippoRAG2 & CIDER \\
\midrule
\multicolumn{8}{c}{\textbf{Correctness}} \\
\midrule
Etrap-main & 1.48 & 1.88 & 2.44 & 1.85 & 2.11 & 2.66 & \textbf{2.88} \\
FinSight-main & 1.26 & 1.95 & 2.42 & 2.10 & 2.10 & 2.75 & \textbf{2.79} \\
Kraan-master & 1.45 & 2.00 & \textbf{2.76} & 1.43 & 1.74 & 2.27 & 2.43 \\
Notes-mcp-main & 1.75 & 1.97 & 2.45 & 1.64 & 2.69 & 2.66 & \textbf{2.88} \\
Stock-agent-ops & 1.39 & 2.67 & 2.73 & 2.11 & 2.11 & 2.44 & \textbf{2.83} \\
GigStream-main & 1.54 & -- & \textbf{2.56} & 2.04 & 2.28 & 2.50 & 2.39 \\
PocketFlow-Tutorial & 1.09 & -- & 2.96 & 1.69 & 1.78 & 2.52 & \textbf{3.04} \\
Complex multi-hop & 1.17 & -- & 2.62 & 1.45 & 2.17 & 3.24 & \textbf{3.69} \\
Internal dataset & 1.07 & -- & 2.27 & 1.02 & 1.26 & 2.48 & \textbf{2.72} \\
\midrule
Average & \cellcolor{scoreblue!19}1.36 & \cellcolor{scoreblue!27}2.09 & \cellcolor{scoreblue!33}2.58 & \cellcolor{scoreblue!23}1.70 & \cellcolor{scoreblue!27}2.03 & \cellcolor{scoreblue!33}2.61 & \cellcolor{scoreblue!36}\textbf{2.85} \\
\midrule
\multicolumn{8}{c}{\textbf{Completeness}} \\
\midrule
Etrap-main & 1.55 & 2.85 & 2.22 & 1.67 & 1.63 & 2.66 & \textbf{3.07} \\
FinSight-main & 1.05 & 2.47 & 2.26 & 1.84 & 2.53 & 2.42 & \textbf{2.89} \\
Kraan-master & 1.27 & 2.27 & 2.20 & 1.34 & 1.57 & 1.67 & \textbf{2.33} \\
Notes-mcp-main & 1.58 & 2.58 & 2.36 & 1.36 & 2.73 & 1.94 & \textbf{3.24} \\
Stock-agent-ops & 1.22 & 2.62 & \textbf{3.01} & 2.38 & 2.55 & 2.17 & 2.70 \\
GigStream-main & 2.03 & -- & 2.43 & 2.32 & 2.34 & 2.00 & \textbf{2.57} \\
PocketFlow-Tutorial & 1.17 & -- & \textbf{3.13} & 1.83 & 2.30 & 2.22 & \textbf{3.13} \\
Complex multi-hop & 1.14 & -- & 2.79 & 1.55 & 2.13 & 2.24 & \textbf{3.70} \\
Internal dataset & 1.12 & -- & 2.45 & 1.14 & 1.34 & 2.28 & \textbf{3.02} \\
\midrule
Average & \cellcolor{scoreblue!19}1.35 & \cellcolor{scoreblue!33}2.56 & \cellcolor{scoreblue!33}2.54 & \cellcolor{scoreblue!23}1.71 & \cellcolor{scoreblue!28}2.12 & \cellcolor{scoreblue!28}2.18 & \cellcolor{scoreblue!37}\textbf{2.96} \\
\midrule
\multicolumn{8}{c}{\textbf{Faithfulness}} \\
\midrule
Etrap-main & 0.84 & \textbf{2.51} & 2.01 & 1.77 & 1.34 & 2.08 & 2.32 \\
FinSight-main & 0.40 & 1.77 & 2.12 & 1.60 & 1.27 & 2.63 & \textbf{2.73} \\
Kraan-master & 0.67 & 1.88 & 2.41 & 0.55 & 0.77 & 2.77 & \textbf{2.82} \\
Notes-mcp-main & 0.93 & 3.13 & 2.70 & 1.91 & 1.51 & 2.95 & \textbf{3.67} \\
Stock-agent-ops & 1.13 & 2.46 & 2.39 & 1.37 & 1.47 & 1.76 & \textbf{2.54} \\
GigStream-main & 0.62 & -- & 1.69 & 1.10 & 1.69 & 1.65 & \textbf{1.79} \\
PocketFlow-Tutorial & 1.11 & -- & 1.69 & 0.90 & 2.00 & 1.83 & \textbf{2.55} \\
Complex multi-hop & 1.12 & -- & 2.43 & 1.05 & 2.40 & 2.77 & \textbf{2.86} \\
Internal dataset & 0.91 & -- & 2.13 & 1.16 & 1.30 & 2.10 & \textbf{2.37} \\
\midrule
Average & \cellcolor{scoreblue!13}0.86 & \cellcolor{scoreblue!30}2.35 & \cellcolor{scoreblue!28}2.17 & \cellcolor{scoreblue!18}1.27 & \cellcolor{scoreblue!21}1.53 & \cellcolor{scoreblue!30}2.28 & \cellcolor{scoreblue!34}\textbf{2.63} \\
\bottomrule
\end{tabular}
\begin{tablenotes}[flushleft]
\footnotesize
\item[] To account for variability in LLM outputs, we report the mean of three independent runs.
\end{tablenotes}
\end{threeparttable}
\end{table*}

\noindent\textbf{Project-specific knowledge is important for SCI clarification.} Base LLM has the lowest average scores on all three metrics: 1.36 for correctness, 1.35 for completeness, and 0.86 for evidence faithfulness. These scores suggest that a brief SCI and the model's parametric knowledge alone provide limited grounds for inferring which project entities a change affects, what responsibilities the relevant components have, and which implementation constraints apply. CIDER induces a schema from the project documents and uses it to guide entity and relation extraction. The resulting graph links project terminology to components, functions, and constraints, providing context for interpreting what a brief SCI means in the current system.

\noindent\textbf{Selecting and integrating evidence remains valuable even when all project documents fit in context.} On each of the five subsets for which ALL Context can accommodate the full documentation, it outperforms Base LLM on all three metrics. Access to the documents thus helps recover context missing from the initial SCI. Across these same five subsets, ALL Context averages 2.09 for correctness, 2.56 for completeness, and 2.35 for evidence faithfulness, compared with 2.76, 2.85, and 2.82 for CIDER. Both methods have access to the project documents, but they differ in how they locate information relevant to a change. CIDER first identifies relevant concepts through retrieval from clusters to entities, then follows graph relations to collect supporting evidence. When that evidence leaves an implementation requirement unresolved, CIDER uses the missing information to guide the next retrieval round.

\noindent\textbf{CIDER's advantage in completeness is particularly pronounced on multi-hop tasks.} On the Complex multi-hop subset, the two graph-based methods, HippoRAG2 and CIDER, achieve the two highest scores for correctness and evidence faithfulness. CIDER achieves the highest score on all three metrics, with 3.69 for correctness, 3.70 for completeness, and 2.86 for evidence faithfulness. Its completeness score is 65.18\% higher than that of HippoRAG2 (3.70 versus 2.24). This gain is consistent with the design of CIDER: its project-specific graph connects related information, and successive retrieval rounds can recover constraints and implementation details that the initial query missed.

\noindent\textbf{CIDER improves both information coverage and evidence support across subsets.} CIDER ranks first or ties for first in 23 of the 27 comparisons across nine subsets and three metrics. Compared with Base LLM, its average correctness, completeness, and evidence faithfulness scores improve by 110.25\%, 119.70\%, and 205.93\%, respectively. Compared with HippoRAG2, the relative gains are 9.06\%, 35.97\%, and 15.14\%. Together, these results indicate that CIDER produces more accurate and complete clarifications while grounding their claims more faithfully in the project evidence.

\begin{custommdframed}
\small \faIcon{pencil-alt} \textbf{Answer to RQ1:} CIDER achieves the highest average correctness, completeness, and evidence faithfulness scores. Its advantage in completeness is especially pronounced on multi-hop tasks, where connecting project knowledge and retrieving evidence to fill information gaps helps CIDER recover more implementation details for a brief SCI.
\end{custommdframed}

\subsection{RQ2: Can CIDER retrieve more complete and relevant evidence?}
RQ1 showed that CIDER produces more accurate and complete SCI clarifications. To examine whether this advantage also holds at the retrieval stage, we compare CIDER with three graph-based baselines: HippoRAG2, GraphRAG Global, and GraphRAG Local. We evaluate the first 2,048 tokens retrieved by each method. Context Relevance measures how closely the retrieved content aligns with the SCI, while Evidence Recall measures the proportion of manually selected reference evidence snippets covered by that content. Table~\ref{tab:RQ2} reports three main findings.

\begin{table*}[!t]
\centering
\begin{threeparttable}
\caption{Retrieval performance comparison on RQ2.}
\label{tab:RQ2}
\small
\definecolor{scoreblue}{RGB}{123,197,216}
\setlength{\tabcolsep}{1pt}
\begin{tabular}{>{\raggedright\arraybackslash}m{0.17\linewidth}|*{4}{>{\centering\arraybackslash}m{\dimexpr(\linewidth-0.17\linewidth-18\tabcolsep-2\arrayrulewidth)/8\relax}}|*{4}{>{\centering\arraybackslash}m{\dimexpr(\linewidth-0.17\linewidth-18\tabcolsep-2\arrayrulewidth)/8\relax}}}
\toprule
 & \multicolumn{4}{c|}{\textbf{Context Relevance}} & \multicolumn{4}{c}{\textbf{Evidence Recall}} \\
\cmidrule(lr){2-5}\cmidrule(lr){6-9}
Project & \makecell{GraphRAG\\Global} & \makecell{GraphRAG\\Local} & HippoRAG2 & CIDER & \makecell{GraphRAG\\Global} & \makecell{GraphRAG\\Local} & HippoRAG2 & CIDER \\
\midrule
Etrap-main & 0.24 & 0.13 & 0.17 & \textbf{0.52} & 0.37 & 0.47 & 0.38 & \textbf{0.69} \\
FinSight-main & 0.12 & 0.39 & 0.16 & \textbf{0.46} & 0.27 & 0.60 & 0.17 & \textbf{0.87} \\
Kraan-master & 0.37 & 0.33 & 0.62 & \textbf{0.63} & 0.48 & 0.58 & 0.72 & \textbf{0.78} \\
Notes-mcp-main & 0.23 & 0.20 & 0.39 & \textbf{0.56} & 0.37 & 0.34 & 0.39 & \textbf{0.83} \\
Stock-agent-ops & 0.10 & 0.12 & \textbf{0.39} & 0.24 & 0.13 & 0.39 & 0.41 & \textbf{0.43} \\
GigStream-main & 0.11 & 0.14 & \textbf{0.43} & 0.21 & 0.16 & 0.37 & \textbf{0.67} & 0.53 \\
\mbox{PocketFlow-Tutorial} & 0.02 & 0.05 & 0.25 & \textbf{0.40} & 0.16 & 0.18 & 0.26 & \textbf{0.62} \\
Complex multi-hop & 0.00 & 0.01 & 0.14 & \textbf{0.20} & 0.01 & 0.03 & 0.25 & \textbf{0.32} \\
Internal dataset & 0.02 & 0.04 & 0.36 & \textbf{0.47} & 0.25 & 0.37 & 0.43 & \textbf{0.73} \\
\midrule
Average & \cellcolor{scoreblue!13}0.13 & \cellcolor{scoreblue!14}0.16 & \cellcolor{scoreblue!20}0.32 & \cellcolor{scoreblue!24}\textbf{0.41} & \cellcolor{scoreblue!17}0.24 & \cellcolor{scoreblue!22}0.37 & \cellcolor{scoreblue!24}0.41 & \cellcolor{scoreblue!32}\textbf{0.64} \\
\bottomrule
\end{tabular}
\end{threeparttable}
\end{table*}

\noindent\textbf{Under the same context budget, CIDER retrieves content that is more relevant to the SCI on average.} CIDER achieves a mean Context Relevance score of 0.41, compared with 0.32 for HippoRAG2, 0.13 for GraphRAG Global, and 0.16 for GraphRAG Local. It ranks first on seven of the nine subsets. This pattern is consistent with CIDER's retrieval design. Given a brief SCI, CIDER identifies relevant concept clusters, selects entities within those clusters, and follows graph relationships to retrieve passages from the original documents. These connections allow it to retrieve passages about the project concepts involved in the change even when the SCI and the documents use different terminology.

\noindent\textbf{CIDER's advantage is greater for evidence coverage than for context relevance.} CIDER achieves a mean Evidence Recall of 0.64, exceeding the strongest baseline, HippoRAG2 (0.41), by 0.23. It achieves the highest recall on eight of the nine subsets. After each clarification round, CIDER checks which questions the accumulated evidence leaves unanswered and uses those gaps to guide subsequent retrieval. The higher recall is consistent with the aim of recovering implementation details missed in the first round.

\noindent\textbf{Multi-hop evidence is harder to recover even within the same document collection.} PocketFlow-Tutorial and Complex multi-hop share the same project documents, yet all four methods achieve lower Evidence Recall on the multi-hop subset. CIDER's recall falls from 0.62 to 0.32, and HippoRAG2's falls from 0.26 to 0.25. For GraphRAG Global and GraphRAG Local, recall falls from 0.16 to 0.01 and from 0.18 to 0.03, respectively. When clarification requires combining several pieces of evidence, retrieving all the relevant passages remains a challenge.

\begin{custommdframed}
\small \faIcon{pencil-alt} \textbf{Answer to RQ2:} Within a common budget of 2,048 retrieved tokens, CIDER achieves the highest Context Relevance on seven of nine subsets and the highest Evidence Recall on eight. Its most consistent advantage is recovering more of the reference evidence for a given SCI. On the multi-hop subset, CIDER leads the baselines on both metrics, although recovering the full set of supporting passages remains difficult.
\end{custommdframed}

\subsection{RQ3: Can CIDER construct a more reliable knowledge graph?}
\begin{figure*}[!t]
    \centering
    \includegraphics[width=\linewidth]{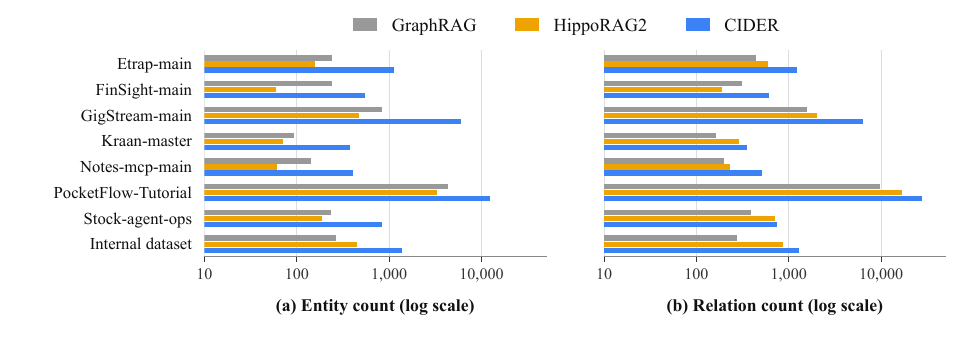}
    \caption{Entity and relation counts in the knowledge graphs constructed by GraphRAG, HippoRAG2, and CIDER across eight projects. Both panels use logarithmic horizontal axes to accommodate differences in graph size.}
    \label{fig:rq3-counts}
\end{figure*}

\begin{figure*}[!t]
    \centering
    \includegraphics[width=\linewidth]{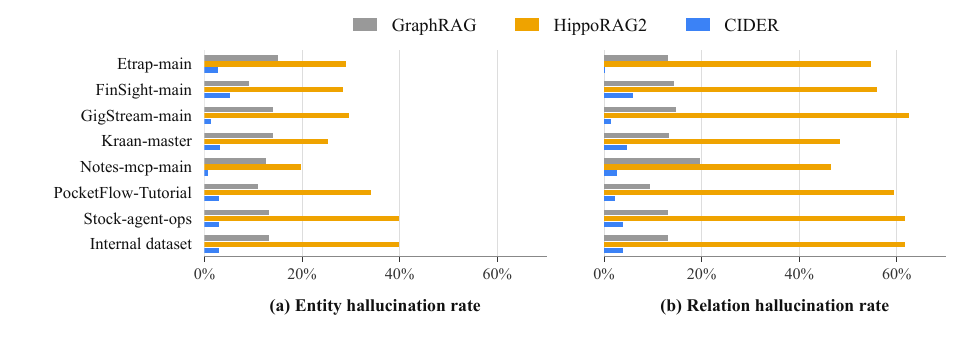}
    \caption{Entity and relation hallucination rates of GraphRAG, HippoRAG2, and CIDER across eight projects. Rates are computed using the document-matching criteria defined in the evaluation setup; lower values indicate greater correspondence with the source documents.}
    \label{fig:rq3-hallucination}
\end{figure*}

In the graph-enhanced retrieval-augmented generation approach to SCI clarification studied in this work, the knowledge graph is a core intermediate artifact connecting project documents to downstream clarification. Its quality directly affects subsequent retrieval and generation. More generally, faithfully and comprehensively representing source knowledge is also important for other graph-based tasks. We therefore compare the knowledge graphs constructed by CIDER, HippoRAG2, and GraphRAG across eight projects. Entity and relation hallucination rates measure how well the extracted knowledge corresponds to the source documents under the document-matching criteria defined above. Entity and relation counts serve as auxiliary measures of graph scale, providing indirect evidence of document knowledge coverage. To ensure a fair comparison, all methods use exact string matching to remove duplicate entities. Figures~\ref{fig:rq3-counts} and~\ref{fig:rq3-hallucination} report graph scale and hallucination rates, respectively, supporting the following two findings.

\noindent\textbf{CIDER achieves the lowest entity and relation hallucination rates.} As shown in Figure~\ref{fig:rq3-hallucination}, CIDER achieves lower entity and relation hallucination rates than both baselines across all eight projects. Its mean entity hallucination rate is 2.74\%, substantially below 12.81\% for GraphRAG and 30.75\% for HippoRAG2. Its mean relation hallucination rate is 3.09\%, also substantially below 13.91\% and 56.36\%, respectively. Under the adopted metrics, these results indicate that CIDER constructs graphs that correspond more faithfully to the source documents, with few unmatched entities or relation endpoints. This advantage is consistent with CIDER's knowledge modeling design: it first induces a domain-adapted schema from the current project's documents and then uses the concept categories and structural information in that schema to guide entity and relation extraction. Compared with the open-ended extraction used by the baselines, the project-specific schema provides an explicit conceptual framework for recognizing project terminology and its relationships, helping reduce errors that arise when identifying domain concepts using general-purpose knowledge alone.

\noindent\textbf{CIDER's lower hallucination rates do not come at the expense of graph scale.} As shown in Figure~\ref{fig:rq3-counts}, CIDER extracts more entities and relations than both baselines across all eight projects. For PocketFlow-Tutorial, the project with the largest document collection, CIDER constructs a graph with 12,358 entities and 27,899 relations, compared with 3,299 entities and 16,757 relations for HippoRAG2 and 4,290 entities and 9,812 relations for GraphRAG. Meanwhile, Figure~\ref{fig:rq3-hallucination} shows that CIDER's entity and relation hallucination rates on this project are only 2.9\% and 2.2\%, respectively. Thus, CIDER extracts more project concepts and their relationships while maintaining very low hallucination rates under the adopted metrics. Graph scale provides auxiliary evidence of knowledge coverage. The case study in the Discussion section offers further support: as shown in Table~\ref{tab:schema-coverage}, CIDER's schema has interpretable associations with the human-summarized functional modules in Etrap-main, while the baselines lack coverage of several categories in this comparison. Together, these results support CIDER's ability to represent project document knowledge more comprehensively while maintaining low hallucination rates.

\begin{custommdframed}
\small \faIcon{pencil-alt} \textbf{Answer to RQ3:} CIDER constructs knowledge graphs that represent the original project document knowledge more comprehensively while maintaining very low entity and relation hallucination rates under the adopted metrics. These graphs provide a reliable knowledge foundation for downstream SCI clarification and may also support other downstream tasks that rely on project knowledge graphs.
\end{custommdframed}

\subsection{RQ4: What are the contributions of the key components in CIDER?}

RQ1--RQ3 examined CIDER's clarification quality, evidence retrieval, and knowledge graph quality, respectively. To further investigate how its key components contribute to the final clarification results, we compare the full CIDER method with two ablation variants: W/O Schema removes the automatic schema construction module, and W/O Iteration removes the iterative intent clarification mechanism. We evaluate the generated clarifications using the same correctness, completeness, and evidence faithfulness metrics as in RQ1. Table~\ref{tab:RQ4} supports the following three findings.

\begin{table*}[!t]
\centering
\setlength{\tabcolsep}{1pt}
\caption{Ablation results of CIDER on the SCI clarification task.}
\label{tab:RQ4}
\small
\definecolor{scoreblue}{RGB}{123,197,216}
\newcommand{\ablcolwidth}{\dimexpr(\linewidth-0.17\linewidth-20\tabcolsep-3\arrayrulewidth)/9\relax}
\begin{tabular}{>{\raggedright\arraybackslash}m{0.17\linewidth}|*{3}{>{\centering\arraybackslash}m{\ablcolwidth}}|*{3}{>{\centering\arraybackslash}m{\ablcolwidth}}|*{3}{>{\centering\arraybackslash}m{\ablcolwidth}}}
\toprule
 & \multicolumn{3}{c|}{\textbf{Correctness}} & \multicolumn{3}{c|}{\textbf{Completeness}} & \multicolumn{3}{c}{\textbf{Faithfulness}} \\
\cmidrule(lr){2-4}\cmidrule(lr){5-7}\cmidrule(lr){8-10}
Project & \makecell{W/O\\Schema} & \makecell{W/O\\Iteration} & CIDER & \makecell{W/O\\Schema} & \makecell{W/O\\Iteration} & CIDER & \makecell{W/O\\Schema} & \makecell{W/O\\Iteration} & CIDER \\
\midrule
Etrap-main & 2.66 & 2.14 & \textbf{2.88} & 2.85 & 2.74 & \textbf{3.07} & 2.25 & 1.80 & \textbf{2.32} \\
FinSight-main & 2.73 & 2.15 & \textbf{2.79} & 2.78 & 2.68 & \textbf{2.89} & 2.50 & 1.44 & \textbf{2.73} \\
Kraan-master & 2.36 & 2.31 & \textbf{2.43} & \textbf{2.46} & 2.33 & 2.33 & 2.65 & 2.50 & \textbf{2.82} \\
Notes-mcp-main & 2.75 & 2.09 & \textbf{2.88} & 2.84 & 2.75 & \textbf{3.24} & 3.30 & 2.10 & \textbf{3.67} \\
Stock-agent-ops & 2.47 & 1.81 & \textbf{2.83} & 2.57 & 2.00 & \textbf{2.70} & 2.50 & 1.36 & \textbf{2.54} \\
GigStream-main & 1.69 & 2.03 & \textbf{2.39} & 1.78 & 2.50 & \textbf{2.57} & 1.15 & 1.05 & \textbf{1.79} \\
\mbox{PocketFlow-Tutorial} & 1.50 & 2.08 & \textbf{3.04} & 1.42 & 2.33 & \textbf{3.13} & 1.88 & 2.41 & \textbf{2.55} \\
Complex multi-hop & 1.42 & 2.48 & \textbf{3.69} & 1.29 & 2.90 & \textbf{3.70} & 2.74 & 2.21 & \textbf{2.86} \\
Internal dataset & 1.67 & 2.32 & \textbf{2.72} & 1.93 & 2.85 & \textbf{3.02} & 1.24 & 2.19 & \textbf{2.37} \\
\midrule
Average & \cellcolor{scoreblue!28}2.14 & \cellcolor{scoreblue!28}2.16 & \cellcolor{scoreblue!36}\textbf{2.85} & \cellcolor{scoreblue!29}2.21 & \cellcolor{scoreblue!33}2.56 & \cellcolor{scoreblue!37}\textbf{2.96} & \cellcolor{scoreblue!29}2.25 & \cellcolor{scoreblue!25}1.90 & \cellcolor{scoreblue!34}\textbf{2.63} \\
\bottomrule
\end{tabular}
\end{table*}

\noindent\textbf{Automatic schema construction improves correctness and completeness, especially on complex multi-hop tasks.} Removing automatic schema construction reduces mean correctness from 2.85 to 2.14, completeness from 2.96 to 2.21, and evidence faithfulness from 2.63 to 2.25. The largest declines in correctness and completeness occur on Complex multi-hop, where the scores fall from 3.69 to 1.42 and from 3.70 to 1.29, respectively. PocketFlow-Tutorial shows a similar pattern, with these two scores falling from 3.04 and 3.13 to 1.50 and 1.42. These results indicate that the contribution of automatic schema construction extends to the final SCI clarification. The project-specific schema provides structural guidance for identifying domain concepts and their relationships, making this knowledge available to subsequent retrieval. When clarification requires combining multiple concepts, constraints, and implementation details, the absence of this knowledge foundation makes it harder to understand the change context and recover key information.

\noindent\textbf{Iterative intent clarification improves both information coverage and evidence support, with a larger effect on evidence faithfulness.} Removing iteration reduces mean correctness, completeness, and evidence faithfulness to 2.16, 2.56, and 1.90, respectively, corresponding to decreases of 0.69, 0.40, and 0.73 relative to full CIDER. Evidence faithfulness declines on all nine subsets, including from 3.67 to 2.10 on Notes-mcp-main and from 2.54 to 1.36 on Stock-agent-ops. Completeness on Complex multi-hop also falls from 3.70 to 2.90. These results indicate that a project knowledge graph alone is insufficient to fully support clarification; identifying and filling evidence gaps for the current SCI is also important. During iteration, CIDER uses unresolved questions to guide further retrieval and accumulates relevant evidence, providing stronger documentary support for the implementation details in the generated clarification.

\noindent\textbf{The two components jointly support SCI clarification through knowledge modeling and evidence use.} Automatic schema construction provides a project-specific conceptual framework for entity and relation extraction, establishing the knowledge foundation for subsequent retrieval. Iterative intent clarification then focuses on the current SCI to identify information gaps and retrieve and integrate additional evidence. The two stages connect knowledge organization with its use in interpreting a concrete change intention. Removing either component reduces the mean scores on all three metrics, while full CIDER achieves the highest mean score on each, indicating that both components contribute to the final clarification quality.

\begin{custommdframed}
\small \faIcon{pencil-alt} \textbf{Answer to RQ4:} Automatic schema construction and iterative intent clarification jointly support high-quality SCI clarification: the former guides the extraction and organization of project knowledge, while the latter continually retrieves and integrates evidence for a specific SCI. Removing either component reduces the mean scores on all three metrics, demonstrating that both contribute to the final clarification performance.
\end{custommdframed}

\subsection{RQ5: How do human evaluators assess the clarification results of CIDER?}

To further examine the reliability of the evaluation results and the practical value of the clarifications in a project context, we conduct two human evaluations. First, we compare model-based and human scores on the public project data. Second, we invite one development expert with five years of software development experience, who provided the internal project data, to assess the usability of CIDER's clarifications for subsequent implementation analysis.

\subsubsection{Agreement between Human and Model-Based Evaluation}
We randomly sample 50 SCIs from the public project dataset and invite two graduate students to independently evaluate the clarifications generated by CIDER and the baselines using the same correctness, completeness, and evidence faithfulness criteria as in RQ1. We average the two evaluators' scores to obtain the final human score for each clarification. To reduce evaluation bias, neither evaluator participated in dataset annotation, and the evaluation is blinded: the evaluators do not know which method generated each clarification when assigning scores.

\begin{figure*}[!t]
    \centering
    \includegraphics[width=0.95\linewidth]{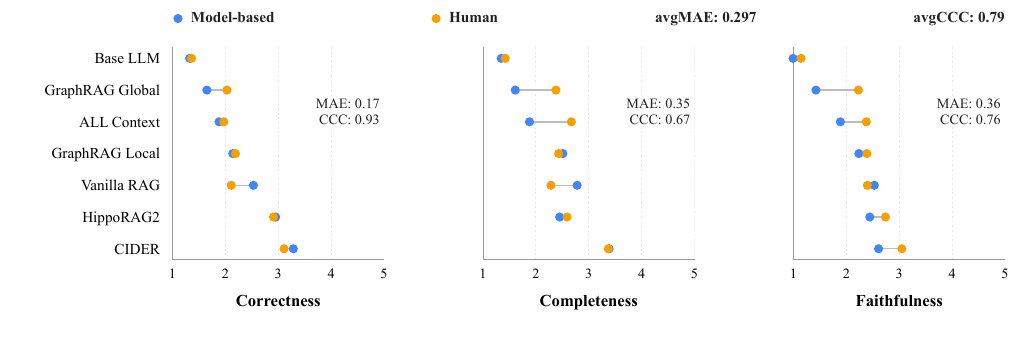}
    \caption{Agreement between Model-based and Human Evaluation on SCI Clarification Quality}
    \label{fig:RQ5}
\end{figure*}

\noindent\textbf{Human evaluation supports CIDER's overall advantage in clarification quality.} As shown in Figure~\ref{fig:RQ5}, human and model-based evaluations exhibit the same overall trend: CIDER performs best on all three metrics, while direct LLM-based clarification performs worst. Thus, the overall advantage of CIDER observed in the preceding experiments is also supported by human judgments.

\noindent\textbf{Model-based and human scores broadly agree, although agreement varies across quality dimensions.} At the method level, the average mean absolute error (MAE) between model-based and human scores is 0.297, and the mean concordance correlation coefficient (CCC) is 0.785. These results indicate that model-based evaluation generally reflects quality differences among methods. Agreement is strongest for correctness, whereas larger discrepancies occur for completeness and evidence faithfulness, on which human evaluators generally assign higher scores. This pattern suggests that human evaluators may be more tolerant of clarifications with partial information coverage and indirect evidence support, while the model-based evaluator applies stricter criteria to information coverage and evidential support.

\subsubsection{Expert Assessment of Clarification Usability}
To examine whether CIDER's clarifications can support implementation analysis in a real project, we ask the development expert described above to evaluate the clarification results on the Internal dataset. The assessment uses a four-level usability scale: 0 for unusable, 0.5 for partially usable but still requiring further clarification, 0.8 for usable with key information correctly clarified and only minor non-critical deviations, and 1.0 for fully usable.

\noindent\textbf{The development expert's assessment indicates that CIDER's clarifications have high usability.} CIDER achieves a mean expert usability score of 0.89, indicating that its clarifications generally provide useful information for subsequent implementation analysis. From the perspective of a developer familiar with the project context, this assessment provides further support for the practical value of CIDER in clarifying project-specific SCIs.

\begin{custommdframed}
\small \faIcon{pencil-alt} \textbf{Answer to RQ5:} Human evaluation supports CIDER's overall advantage in clarification quality, and model-based scores broadly agree with human scores at the method level. Assessment by the internal project's development expert further indicates that CIDER's clarifications provide useful support for subsequent implementation analysis.
\end{custommdframed}

\subsection{RQ6: Do CIDER clarifications improve downstream code generation?}
\label{subsec:rq6}

This subsection examines whether CIDER clarifications help models generate code that implements the behavior intended by an SCI. We first compare two LLMs under different requirement inputs, then examine CIDER's value for coding agents through SCI clarification quality and code generation. In addition to SCI, human reference clarification, and CIDER clarification, we include clarifications from the six baselines described earlier to compare the downstream effects of different clarification sources.

\noindent\textbf{Dataset construction and requirement--implementation correspondence.} Drawing on NFEI's approach to linking requirements, reference implementations, and evaluation test generation~\cite{li2026nfei}, we construct coding tasks from the existing SCI dataset in Section~\ref{subsec:dataset}. For each candidate SCI, we use its human reference clarification and supporting documents to identify the target functionality, the objects involved, the expected behavior, and explicitly stated constraints. We then locate the corresponding implementation in a fixed version of the project code. Component names and keywords help identify candidate locations. We further examine call relationships, data processing, and state changes at these locations to verify that they implement the intended task.

We review this correspondence along three dimensions. First, \textit{functional alignment}: the SCI, human reference clarification, and target code must concern the same operation or capability, rather than merely the same component. Second, \textit{behavioral and constraint alignment}: we check whether the specified inputs, triggers, outputs or state changes, and explicitly stated configuration, data-handling, and exceptional-condition constraints correspond to the target code and its context. Third, \textit{implementation scope}: we identify the code locations necessary for the selected implementation target. When a target spans multiple locations, we group them into one task and retain the surrounding dependencies as context.

The candidate set contains 72 SCIs from ETRAP, PocketFlow-Tutorial-Codebase, and Stock-agent-ops. The first author reviews requirement--implementation correspondence and the completeness of the evaluation inputs, retaining 59 tasks: 20, 23, and 16 from the three projects, respectively.

For each retained task, we preserve its SCI, human reference clarification, document evidence, project version, and target code locations. We hide the target implementation while retaining the remaining code context, and keep the original code as the reference implementation on the evaluation side. Thus, the experiment asks models to complete the target implementation at given locations. A task may contain multiple code gaps, and different SCIs may involve overlapping implementation locations.

\noindent\textbf{Test generation and review.} For each task, we provide GPT-6 Astra with the initial SCI, human reference clarification, and corresponding ground-truth (GT) code to generate task-related functional tests. The SCI and human reference clarification specify the functional objectives and implementation requirements to be checked, while the GT code supplies the interfaces, data structures, and implementation context needed to construct executable tests. The first author manually reviews the generated functional tests before they are used for evaluation.

The review focuses on the correspondence between task objectives and test inputs, expected results, and assertions. We check inputs, expected outputs, state changes, and constraints against the requirements, including applicable boundary and exceptional conditions, and remove tests unrelated to the task. For configuration or script tasks, we use static checks to verify the relevant declarations or operations.

We then execute these evaluation checks on both the reference implementation and the version with the target code hidden. For all 59 tasks, the reference implementation passes the retained evaluation checks, whereas the version with the target code hidden fails at least one check related to the target behavior. The reviewed and validated evaluation checks are used to evaluate generated code.

\noindent\textbf{Evaluation settings.} For direct code generation by LLMs, we compare three categories of requirement inputs, comprising nine conditions in total: \textit{SCI}, which provides the initial change intention without externally supplied clarification; \textit{SCI + human reference clarification}, which supplements the SCI with its human reference clarification; and \textit{SCI + automatic clarification}, which supplements the SCI with clarification generated by CIDER or another baseline method. Automatic clarification comprises seven methods: Base LLM, ALL Context, Vanilla RAG, GraphRAG Global, GraphRAG Local, HippoRAG2, and CIDER.

In the coding-agent experiment, the SCI baseline includes the agent's self-clarification process: the agent receives the initial SCI, project code with the target implementation hidden, and documentation, independently clarifies the SCI, and then generates code. The other conditions supplement the SCI with human reference clarification or clarification generated by the corresponding method. All agent conditions retain access to the same project code and documentation. Within each coding configuration, we use the same invocation interface, prompt template, and generation parameters across input conditions. Method rankings use the conditions with observed Pass@1 on the same 59 tasks, target locations, and evaluation checks. ALL Context is excluded from these rankings because its clarifications cover only 36 tasks.

The evaluation checks are withheld from the evaluated models. One candidate implementation is generated for each evaluated task and input condition. Running the evaluation checks or iteratively repairing code based on their feedback is not permitted during code generation. We use Pass@1~\cite{chen2021evaluating} to measure the proportion of tasks for which the single generated candidate passes all evaluation checks.

\subsubsection{CIDER for Direct Code Generation by LLMs}
\begin{figure*}[!t]
    \centering
    \includegraphics[width=\linewidth]{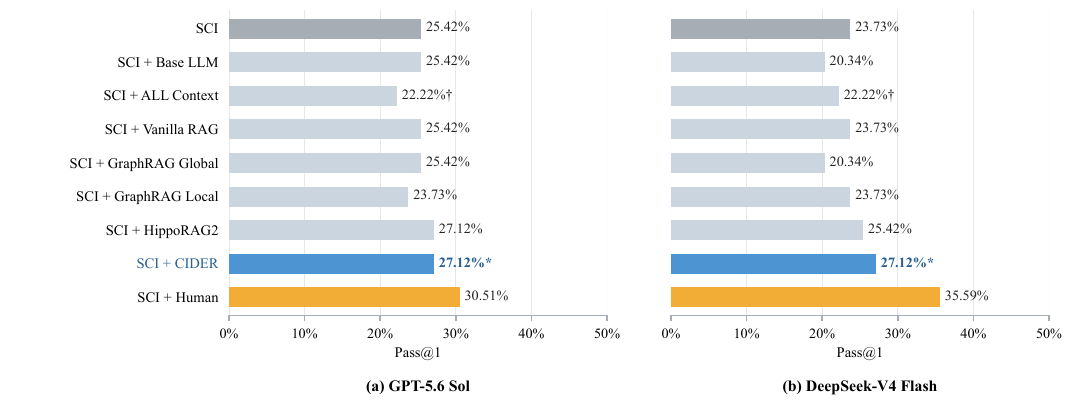}
    \caption{Pass@1 of direct LLM code generation under different clarification inputs. A dagger ($\dagger$) marks illustrative ALL Context reference values for the 36 tasks with available clarifications (excluding the 23 PocketFlow tasks). An asterisk (*) marks CIDER when it ranks first or ties for first among the automatic methods with measured results.}
    \label{fig:rq6-llm-expanded}
\end{figure*}

We provide GPT-5.6 Sol and DeepSeek-V4 Flash with the project code context after hiding the target implementation, together with one of the nine requirement inputs. Figure~\ref{fig:rq6-llm-expanded} presents their Pass@1 results.

\noindent\textbf{Clarifying SCIs with CIDER improves the code-generation pass rate of both LLMs.} With CIDER clarification, GPT-5.6 Sol's Pass@1 increases from 25.42\% under SCI to 27.12\%, and DeepSeek-V4 Flash's increases from 23.73\% to 27.12\%, corresponding to gains of 1.70 and 3.39 percentage points. With the code context held constant, these results indicate that the project-specific implementation information supplied by CIDER can help the models generate code that better meets task requirements. Among automatic clarification methods, CIDER ties with HippoRAG2 on GPT-5.6 Sol (27.12\%) and ranks first on DeepSeek-V4 Flash (27.12\%), followed by HippoRAG2 (25.42\%).

\noindent\textbf{The downstream benefit of automatic clarification varies with the clarification source and the coding model.} As shown in Figure~\ref{fig:rq6-llm-expanded}, GraphRAG Local clarification lowers Pass@1 from 25.42\% to 23.73\% on GPT-5.6 Sol and matches the SCI-only result of 23.73\% on DeepSeek-V4 Flash. Base LLM clarification matches the SCI-only result on GPT-5.6 Sol (25.42\%) but lowers Pass@1 on DeepSeek-V4 Flash from 23.73\% to 20.34\%.

\noindent\textbf{Human reference clarification further improves the code-generation pass rate.} It achieves 30.51\% for GPT-5.6 Sol and 35.59\% for DeepSeek-V4 Flash, the highest result in each configuration. This further supports the value of clarifying task intentions before coding: with the code context held constant, more explicit and sufficient implementation requirements assist code generation. The gap between CIDER and human reference clarification indicates room to improve task interpretation, coverage of key implementation details, and organization of project information for downstream use.

\subsubsection{CIDER for Coding Agents}
We examine CIDER's value for coding agents through clarification quality and code generation, selecting Codex and OpenCode, both configured with GPT-5.6 Sol. First, Codex and OpenCode independently generate clarifications from the SCI, project code with the target implementation hidden, and documentation. We compare their clarifications with those produced by CIDER. In the subsequent code-generation experiment, the SCI baseline uses the agent's self-generated clarification, while the other conditions use human reference clarification or clarifications produced by CIDER and the six baselines. The corresponding agent then generates code.

\noindent\textbf{CIDER outperforms the evaluated agents in both clarification correctness and completeness.} Using the metrics defined in Section~\ref{subsec:clarification-metrics}, we report the comparison in Table~\ref{tab:rq6-clarification}.

\begin{table}[!htbp]
\centering
\caption{SCI clarification quality of CIDER and two coding agents evaluated independently.}
\label{tab:rq6-clarification}
\footnotesize
\definecolor{scoreblue}{RGB}{123,197,216}
\setlength{\tabcolsep}{4pt}
\renewcommand{\arraystretch}{1.12}
\begin{tabular}{>{\raggedright\arraybackslash}m{0.22\linewidth}|*{3}{>{\centering\arraybackslash}m{\dimexpr(\linewidth-0.22\linewidth-8\tabcolsep-\arrayrulewidth)/3\relax}}}
\toprule
\textbf{Method} & \textbf{Correctness} & \textbf{Completeness} & \makecell{\textbf{Evidence}\\\textbf{faithfulness}} \\
\midrule
Codex & \cellcolor{scoreblue!18}1.93 & \cellcolor{scoreblue!18}0.71 & \cellcolor{scoreblue!36}\textbf{2.89} \\
OpenCode & \cellcolor{scoreblue!18}2.58 & \cellcolor{scoreblue!18}2.07 & \cellcolor{scoreblue!18}2.18 \\
CIDER & \cellcolor{scoreblue!36}\textbf{3.20} & \cellcolor{scoreblue!36}\textbf{3.26} & \cellcolor{scoreblue!18}2.58 \\
\bottomrule
\end{tabular}
\end{table}

CIDER achieves a correctness score of 3.20, exceeding Codex's 1.93 and OpenCode's 2.58, and obtains the highest completeness score of 3.26, compared with 0.71 and 2.07, respectively. Codex achieves the highest evidence faithfulness score of 2.89, compared with 2.58 for CIDER and 2.18 for OpenCode. Thus, CIDER's advantage lies in clarification correctness and information coverage, while Codex scores higher in evidence faithfulness. These results support the value of dedicated SCI clarification for providing more accurate and complete implementation requirements before coding.

\begin{figure*}[!t]
    \centering
    \includegraphics[width=\linewidth]{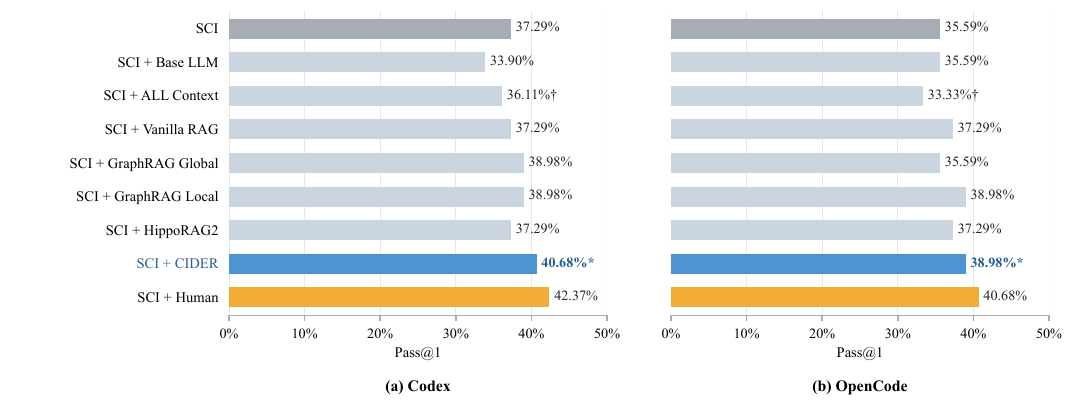}
    \caption{Pass@1 of agent code generation under different clarification inputs. A dagger ($\dagger$) marks illustrative ALL Context reference values for the 36 tasks with available clarifications (excluding the 23 PocketFlow tasks). Both agents use GPT-5.6 Sol. SCI denotes the baseline in which the agent first clarifies the SCI using project code and documentation, then generates code. An asterisk (*) marks CIDER when it ranks first or ties for first among the automatic methods with measured results.}
    \label{fig:rq6-agent-expanded}
\end{figure*}

\noindent\textbf{CIDER clarification improves the code-generation pass rate in both agent configurations.} As shown in Figure~\ref{fig:rq6-agent-expanded}, compared with the SCI baseline in which agents independently clarify the SCI using project code and documentation before generating code, CIDER clarification increases Codex's Pass@1 from 37.29\% to 40.68\% and OpenCode's from 35.59\% to 38.98\%, both gains of 3.39 percentage points. Even when agents can access project code and documentation, CIDER clarification increases the proportion of tasks passing all evaluation checks, supporting the value of supplying project-specific implementation information before coding.

Compared with other automatic clarification methods, CIDER achieves the highest Pass@1 for Codex and jointly the highest for OpenCode. Codex achieves 40.68\% with CIDER clarification, exceeding the 38.98\% obtained with GraphRAG Local and GraphRAG Global, and the 37.29\% obtained with Vanilla RAG and HippoRAG2. OpenCode achieves 38.98\% with either CIDER or GraphRAG Local clarification, exceeding the 37.29\% obtained with Vanilla RAG and HippoRAG2, and the 35.59\% obtained with Base LLM and GraphRAG Global. Together with the direct-generation results, CIDER achieves the highest or jointly highest result among automatic clarification methods in all four configurations.

\noindent\textbf{CIDER can serve as a clarification tool before coding, providing agents with more explicit implementation inputs.} CIDER draws on project materials to identify the objects, constraints, and processing steps involved in a change, adding implementation information implicit in a brief SCI to the coding input. The pass-rate gains in both agent configurations support this use of CIDER. Human reference clarification achieves 42.37\% for Codex and 40.68\% for OpenCode, both higher than CIDER, indicating a remaining gap between automatic and human reference clarification.

\begin{mdframed}[style=customstyle,nobreak=true]
\small \faIcon{pencil-alt} \textbf{Answer to RQ6:} CIDER clarifications improve downstream code generation in the evaluated configurations. They increase Pass@1 over SCI-only input for both direct LLMs and over the agents' own clarification before coding for both coding agents. Among the automatic clarification methods evaluated on all 59 tasks, CIDER achieves the highest or jointly highest Pass@1 in all four configurations. These results support CIDER's practical value in organizing project knowledge into implementation requirements for downstream coding. Human reference clarification achieves the highest Pass@1 in all four configurations, indicating further room to improve automatic clarification.
\end{mdframed}

\section{Case Study}

We select an SCI from the ETRAP project, ``support users in creating accounts and conducting transactions,'' to examine how different methods connect a brief change intention to its project implementation context. This SCI contains two goals, account creation and transaction processing, but does not specify the account type, the creation procedure, or the processing and verification steps involved in transactions. In ETRAP, interpreting these goals requires connecting project knowledge about organizational NEAR accounts, smart contracts, database change data capture, and blockchain transaction evidence.

\begin{figure*}[!t]
    \centering
    \includegraphics[width=0.99\linewidth,trim=0.755in 0.216in 1.331in 0.432in,clip]{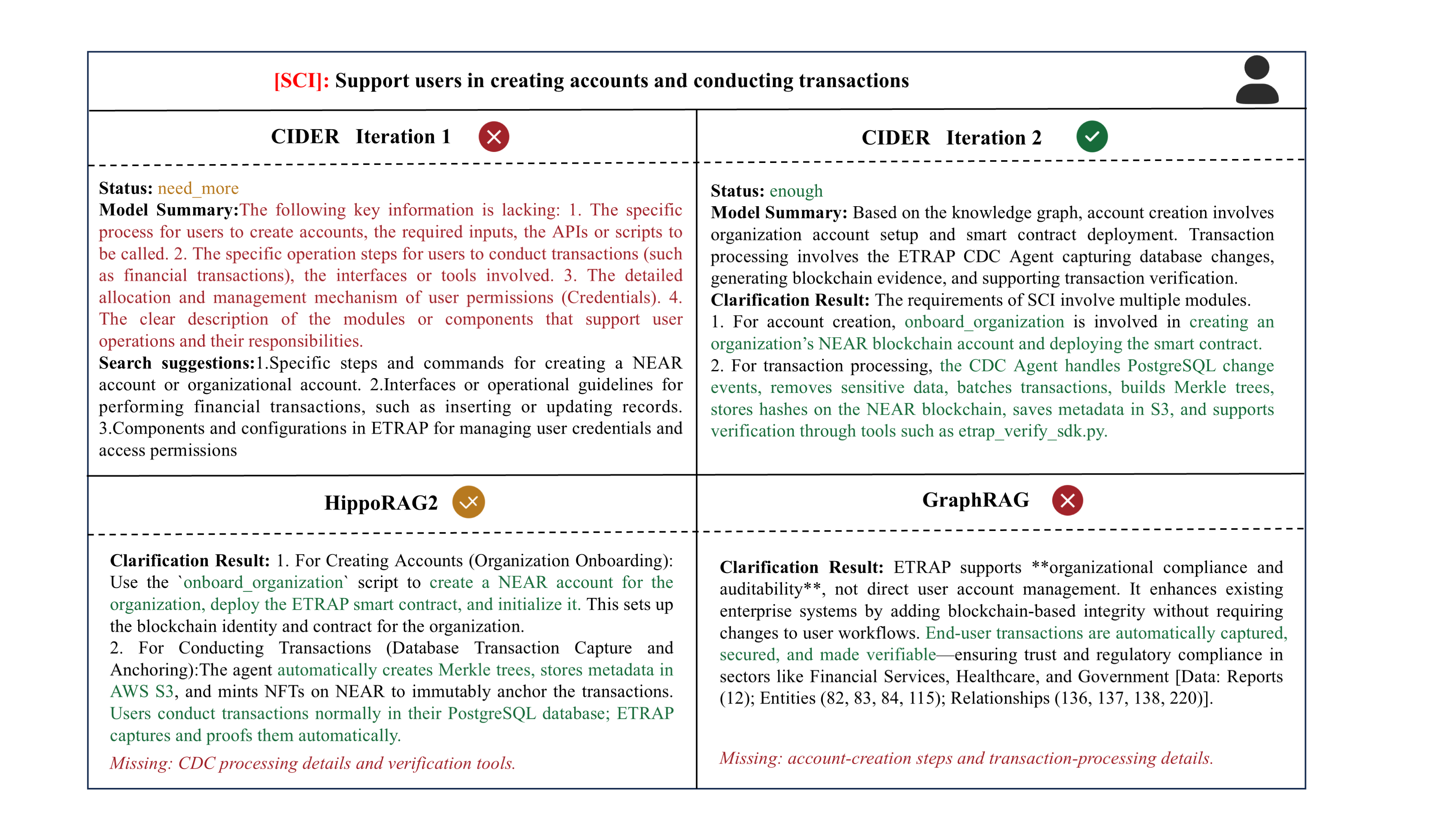}
    \caption{SCI clarification in ETRAP. Green highlights clarified implementation details, red marks missing clarification, and the yellow icon denotes partial clarification. Italicized ``Missing'' notes are author annotations.}
    \label{fig:case}
\end{figure*}

The baselines provide some project context but still omit key implementation details. As shown in Figure~\ref{fig:case}, GraphRAG mainly describes ETRAP's organizational compliance, auditability, and automatic transaction capture capabilities. Although this provides project background, it does not explain how to create an organizational account or detail the transaction processing and verification steps. The two goals in the initial SCI therefore remain insufficiently clarified. HippoRAG2 provides a more specific result: it connects account creation to the \texttt{onboard\_organization} script, organizational NEAR accounts, and smart contract deployment, and mentions Merkle trees, S3 storage, and blockchain anchoring for transaction processing. However, its answer still omits the CDC Agent's processing responsibilities, sensitive data removal and batching steps, and specific verification tools. These omissions make it difficult for developers to fully understand how database changes become verifiable transaction records.

CIDER first identifies information gaps to guide further retrieval. In the first iteration, CIDER returns \texttt{need\_more}, indicating that the available information is insufficient to explain the account creation procedure and required scripts, transaction operations and supporting tools, credential and permission configuration, and the responsibilities of the modules supporting these operations. It then proposes further retrieval about NEAR or organizational account creation, transaction operation interfaces, and ETRAP credential and access configuration. This step decomposes the broad concepts of ``accounts'' and ``transactions'' into specific questions that require project knowledge, giving subsequent retrieval clearer targets.

Subsequent clarification expands the two abstract goals into concrete project operations and processing steps. In the second iteration, CIDER explicitly connects account creation to \texttt{onboard\_organization}, explaining that this operation creates the organization's NEAR account and deploys its smart contract. For transaction processing, the result explains how the CDC Agent handles PostgreSQL change events, removes sensitive data, batches transactions, and constructs Merkle trees. It also describes how hashes are stored on NEAR, metadata is saved to S3, and transactions are verified using tools such as \texttt{etrap\_verify\_sdk.py}. Account creation thus gains a concrete operational entry point and project object, while transaction processing is expanded into connected steps for change capture, data processing, blockchain anchoring, and verification. Compared with the baseline results, these details clarify which components the change involves and how they work together to support the original goals.

\noindent\textbf{Case implications.} This case illustrates how iterative clarification driven by information gaps supplements project context. CIDER identifies unresolved questions in the first iteration and provides key implementation details for account creation and transaction processing in the subsequent result. By connecting project objects, processing steps, and tools left implicit in the brief SCI, it provides more specific grounds for subsequent implementation analysis.

\section{Discussion}

\subsection{The Role of Automatic Schema Construction}

To further analyze why automatic schema construction helps SCI clarification, we use ETRAP, a blockchain auditing platform, as a case study. We examine whether the schema generated by CIDER reflects how project knowledge is organized and how it supports knowledge extraction. ETRAP has only six short documents, making it feasible to read all the materials, summarize the project's functional modules, and examine the specific concepts involved in each module. We then compare these human-summarized modules with the top-level concept clusters automatically generated by CIDER and examine how CIDER, GraphRAG, and HippoRAG2 cover these knowledge categories.

\noindent\textbf{Automatic schema construction provides domain guidance without requiring a manually predefined schema for each project.} Specialized terminology and its context complicate knowledge extraction from domain documents~\cite{van-cauter-yakovets-2024-ontology}. In software projects, private component names, domain concepts, and implementation conventions make it difficult to reliably identify entities and their relationships using general-purpose language knowledge alone. A predefined knowledge schema makes domain concepts explicit and provides guidance for knowledge extraction. For example, Liu et al.~\cite{liu2019apisummaries} use a predefined schema to organize classes, methods, and parameters extracted from API documentation and link them to descriptions of their functionality and usage constraints. Chen et al.~\cite{chen2018implicit} also show that incorporating relation constraints into the joint selection of candidate predictions can reduce conflicts and improve relation extraction precision.

However, manually constructing schemas requires substantial involvement from knowledge engineers or domain experts~\cite{zhang2025schema}. When moving to another project, component responsibilities, data structures, and terminology may change, requiring the original categories to be adapted~\cite{ye2023schema}. CIDER directly induces concept clusters and superclasses from the current project's documents and uses concept descriptions to specify the knowledge represented by each category. Different projects can therefore reuse the same construction procedure while retaining their own knowledge categories, without requiring experts to define a schema from scratch for every project.

\noindent\textbf{The automatically generated schema reflects human-summarized functional modules and further distinguishes knowledge within them.} As shown in Table~\ref{tab:schema-coverage}, multiple concept clusters have corresponding human-summarized modules. For example, Batch Processing Operations and Parameters groups batching operations with parameters such as \texttt{BATCH\_SIZE} and \texttt{BATCH\_TIMEOUT}, corresponding to the CDC Agent Batch Processing Module. This association also illustrates how the schema can support clarification. When an SCI concerns changes to the batching strategy, the model can identify the relevant module and use the batch-size and waiting-time parameters to locate implementation evidence. Similarly, Storage Components and Data Operations includes PostgreSQL, Redis, and S3 and their associated operations, matching the storage functionality identified in the human summary.

Some functional modules correspond to multiple concept clusters. For example, the human-summarized Data and Blockchain Verification Module involves separate schema clusters concerning data units, blockchain verification, and data verification with audit traceability. In the human summary, we group these concepts together because they jointly support verification. For knowledge extraction, organizing the data involved in verification, the verification operations, and the audit records separately helps the model identify more specific knowledge within the module. These correspondences indicate that CIDER can identify meaningful project knowledge categories from documents without being given the human module labels in advance.

\begin{table*}[!t]
\centering
\begin{threeparttable}
\caption{Semantic associations of CIDER schema clusters and category coverage in Etrap-main.}
\label{tab:schema-coverage}
\small
\definecolor{schemablue}{RGB}{123,197,216}
\setlength{\tabcolsep}{3pt}
\renewcommand{\arraystretch}{1.18}
\begin{tabular}{>{\raggedright\arraybackslash}m{0.30\linewidth}|>{\raggedright\arraybackslash}m{0.32\linewidth}|*{3}{>{\centering\arraybackslash}m{\dimexpr(\linewidth-0.62\linewidth-10\tabcolsep-2\arrayrulewidth)/3\relax}}}
\toprule
\textbf{Human-Summarized Module} & \textbf{Cluster in CIDER Schema} & \textbf{GraphRAG} & \textbf{HippoRAG2} & \textbf{CIDER} \\
\midrule
\multirow{3}{=}[-3pt]{Data and Blockchain Verification Module} & Data Units and Metadata & \ding{55} & \ding{55} & \cellcolor{schemablue!16}\ding{51} \\
\addlinespace[3pt]
 & Blockchain Data Verification & \ding{51} & \ding{51} & \cellcolor{schemablue!16}\ding{51} \\
\addlinespace[3pt]
 & Data Verification and Audit Traceability & \ding{51} & \ding{51} & \cellcolor{schemablue!16}\ding{51} \\
\midrule
NEAR Contract Module & Compliance and Security Requirements & \ding{55} & \ding{55} & \cellcolor{schemablue!16}\ding{51} \\
\midrule
\multirow{2}{=}[-4.5pt]{Organizational Onboarding Deployment Module} & ETRAP System Architecture & \ding{51} & \ding{55} & \cellcolor{schemablue!16}\ding{51} \\
\addlinespace[3pt]
 & Transaction Platform and Organizational Entities & \ding{51} & \ding{51} & \cellcolor{schemablue!16}\ding{51} \\
\midrule
CDC Agent Batch Processing Module & Batch Processing Operations and Parameters & \ding{55} & \ding{51} & \cellcolor{schemablue!16}\ding{51} \\
\midrule
Data Change Capture Module & Data Operations and Blockchain Components & \ding{51} & \ding{51} & \cellcolor{schemablue!16}\ding{51} \\
\midrule
Database storage module & Storage Components and Data Operations & \ding{51} & \ding{51} & \cellcolor{schemablue!16}\ding{51} \\
\midrule
\textemdash & Document Structure and Appendices & \ding{55} & \ding{51} & \cellcolor{schemablue!16}\ding{51} \\
\bottomrule
\end{tabular}
\begin{tablenotes}[flushleft]
\footnotesize
\item[] Each functional cluster is listed under one primary module. \ding{51}/\ding{55}: covered/not covered. \textemdash: documentation structure without a separate functional-module label.
\end{tablenotes}
\end{threeparttable}
\end{table*}

\noindent\textbf{Schema guidance helps extract project knowledge that may otherwise be missed, providing evidence for SCI clarification.} We map the entities extracted by the three methods to the concept clusters listed in Table~\ref{tab:schema-coverage}. A method is considered to cover a category if at least one of its extracted entities corresponds to that cluster. CIDER covers all categories in the table, whereas both GraphRAG and HippoRAG2 lack coverage of Data Units and Metadata and Compliance and Security Requirements. GraphRAG also lacks coverage of Batch Processing Operations and Parameters, while HippoRAG2 lacks coverage of ETRAP System Architecture. These differences are directly relevant to SCI clarification. For example, even if a model identifies the component that needs to be modified, missing parameters or security constraints can still prevent it from explaining how the change should be implemented and which conditions must be satisfied.

RQ3 and RQ4 complement this observation from different perspectives. Across the eight projects in RQ3, CIDER extracts more entities and relations than the baselines (Figure~\ref{fig:rq3-counts}). Under the document-matching metrics adopted in this study, it also achieves the lowest mean entity and relation hallucination rates, at 2.74\% and 3.09\%, respectively (Figure~\ref{fig:rq3-hallucination}). RQ4 directly compares clarification results with and without automatic schema construction. Removing this component reduces mean correctness from 2.85 to 2.14 and mean completeness from 2.96 to 2.21. Taken together, these results support CIDER's ability to automatically construct a project-specific schema that helps the model interpret domain knowledge and improves the accuracy and coverage of knowledge extraction, thereby providing a reliable knowledge graph for subsequent SCI clarification.

\subsection{Threats to Validity}

\textbf{Internal Validity:} Internal validity concerns the threats that arise from the design and execution of our study. These threats mainly stem from choices made in the experimental process. First, the dataset was manually constructed, and the annotations may therefore be affected by subjective judgment. To mitigate this threat, we involved three Ph.D. students, each with three years of software development experience. Two students who had not participated in the design of CIDER constructed the instances from project documents, and the third reviewed them for task clarity, consistency, evidence traceability, evidential support, and the need for clarification. The corresponding annotator and reviewer discussed and revised instances that failed the initial review. Only instances that met all criteria by agreement were retained; unresolved instances were discarded.

\noindent\textbf{External Validity:} External validity concerns the threats to generalizing our findings. First, our dataset is drawn from seven public GitHub projects and one internal industrial project. Although these projects cover multiple domains, including blockchain, cloud computing, finance, and agent frameworks, and contain relatively rich engineering documents, their scale and domain coverage are still limited. Therefore, further validation is needed on other types of software projects, particularly additional industrial projects with different documentation styles, knowledge organization patterns, and business contexts, as well as projects with limited high-quality documentation. Second, external validity may also be affected by model selection. To control experimental cost, we used DeepSeek-V3 \cite{liu2024deepseek} as the clarification model. As a result, the observed performance may be partly tied to the capabilities and limitations of this specific model, and the findings may vary when other foundation models are used.

\section{Related Work}
\subsection{Requirements Clarification}
Intent clarification generally aims to transform vague natural-language intents into clearer and more actionable specifications. In requirements engineering, this often proceeds through elicitation, negotiation, refinement, or reformulation of user requirements. Early work by Knauss et al. \cite{knauss2015patterns} characterizes clarification as a continuous activity intertwined with project communication, rather than a one-time step in requirements elicitation. In conversational information seeking, Aliannejadi et al. \cite{aliannejadi2019asking} studied how to select clarifying questions based on the initial query and conversation history to better understand users' information needs.

Another line of work reduces ambiguity by constraining how requirements are expressed. Giannakopoulou et al. \cite{giannakopoulou2020formal} proposed FRET, which uses a restricted natural language to support requirements specification, formal interpretation, and interactive analysis. Veizaga et al. \cite{veizaga2021rimay} subsequently developed Rimay, a controlled natural language that specifies the structure and required information of functional requirements, helping analysts explicitly describe actors, conditions, and system responses. Building on this approach, Paska \cite{veizaga2024paska} detects quality problems in natural-language requirements and recommends suitable Rimay patterns to assist analysts in revising unclear or incomplete statements. These methods provide explicit structures for expressing requirements and identifying deficiencies in their formulation.

With the development of LLMs, researchers have increasingly explored automatic question generation and interactive requirements refinement. ClarifyGPT \cite{mu2024clarifygpt} uses code consistency checking to detect ambiguous requirements, generates targeted clarification questions, and incorporates user feedback into code generation. Wu and Fard \cite{wu2025humanevalcomm} introduced HumanEvalComm to evaluate whether LLMs can ask clarifying questions when requirements are inconsistent, ambiguous, or incomplete. They also proposed Okanagan, which uses multiple rounds of question asking and feedback to clarify task descriptions. Related advances in task-oriented dialogue include ASKToACT \cite{zhang2025asktoact}, which clarifies missing information needed for tool invocation and incorporates self-correction, and the framework by Steindl et al. \cite{steindl2025improved}, which structures dialogue processing around state tracking and self-checking. ASK \cite{sahay2025ask} combines aspect-based and document-retrieval-based clarification to address different sources of ambiguity in user queries. More recently, ClarifySTL \cite{fang2026clarifystl} detects vague or ambiguous requirements, elicits supplementary information through interaction, and transforms the clarified requirements into signal temporal logic specifications.

However, the above methods clarify user requirements by interacting with stakeholders or controlled languages to resolve ambiguities. In the context of SCI clarification, the main challenge is not the absence of user intent, but the lack of project-specific implementation context. Developers must identify concrete reference objects from brief change descriptions, locate affected components, extract dispersed constraints and design rationales from heterogeneous documents, and infer feasible implementation paths. Since these methods are not designed for such document-grounded clarification processes, they cannot directly support developers in clarifying SCI.

\subsection{Requirements Question Answering}
Another related line of work supports requirements understanding through question answering or interactive assistance. Engineers often need to consult specifications, regulations, and domain documents to interpret requirements. Earlier work on privacy-policy QA explored how to help users find relevant information in lengthy specialized documents. Ravichander et al. \cite{ravichander2019privacyqa} introduced PrivacyQA to study evidence identification and answerability for user questions about mobile application privacy policies. Ahmad et al. \cite{ahmad2020policyqa} subsequently proposed PolicyQA, which formulates privacy-policy QA as a reading comprehension task with short answer spans, reducing the need for users to locate the desired information within long retrieved passages or lists of sentences.

In requirements engineering, Abualhaija et al. \cite{abualhaija2022multidocument} investigated automated QA for compliance requirements across multiple regulatory documents, combining relevant passage retrieval with answer extraction. Their COREQQA tool \cite{abualhaija2022coreqqa} helps engineers interpret compliance requirements by locating answers in legal and regulatory documents. Extending QA support to natural-language requirements analysis, QAssist \cite{ezzini2023ai} applies BERT \cite{devlin2019bert} and T5 \cite{raffel2020exploring} to identify relevant information in requirements and external domain knowledge, and to answer engineers' questions.

More recently, Yang et al. \cite{yang2025evaluating} evaluated LLM-based requirements QA in industrial aerospace software. Their study considers questions involving text, tables, and formulas, and compares zero-shot, few-shot, and retrieval-augmented settings. The results highlight both the potential of LLMs for requirements understanding and the remaining difficulties associated with domain-specific knowledge and hallucinated answers.

These studies show the value of external document evidence for requirements understanding. However, these methods are also insufficient for SCI clarification. They are designed to answer explicit questions or retrieve requirement-related evidence, which assumes that engineers already know what to ask. In contrast, SCIs are often brief and underspecified, and developers may not know in advance which project-specific details are missing. Moreover, QA methods typically provide isolated answers rather than synthesizing dispersed evidence from multimodal documents with obscure terminology into a coherent understanding of affected components, constraints, and implementation paths.

\section{Conclusion}
This paper proposes CIDER to help developers understand SCIs. The method models heterogeneous project documentation as a project-specific knowledge graph and employs an iterative retrieval-and-clarification mechanism to transform brief SCIs into project-specific implementation requirements by synthesizing project context. Experimental results show that CIDER consistently outperforms direct LLM-based methods and existing RAG approaches in clarification quality, evidence retrieval, and graph reliability. These findings suggest that combining structured knowledge modeling with iterative evidence refinement can more effectively support SCI clarification in real-world software project development. 
In future work, we plan to advance the method of generating change plans based on clarified change requirements, moving towards a fully automated process from change intent to change code generation.

\section {Data Availability}
The source code and evaluation scripts are included in the anonymous replication package, available at \url{https://doi.org/10.5281/zenodo.21038874}. Due to confidentiality agreement restrictions, we are unable to disclose the internal company data. Therefore, we only release the dataset collected and curated from GitHub, which includes processed documents from seven projects and 217 manually constructed instances for evaluation.

\bibliographystyle{IEEEtran}
\bibliography{main}

\end{document}